\documentclass{aastex701}

\usepackage{longtable,booktabs,array,tabularx}
\usepackage{natbib}

\begin{document}

\title{A Representative Transiting Exoplanet Census of the Milky Way Disk with the Vera C. Rubin Observatory: A Staged Post-LSST Survey for Rubin2036 and Astro2030}
 
\author[0009-0006-2305-7183]{Corley, S.}
\affiliation{School of Earth and Space Exploration, Arizona State University, 781 E Terrace Mall, Tempe, AZ 85287-6004, United States}
\email{sdcorle1@asu.edu}
\author[0000-0002-6617-3823]{Cáceres, C.}
\affiliation{Instituto de Astrofísica, Departamento de Física y Astronomía, Facultad de Ciencias Exactas, Universidad Andrés Bello, Fernández Concha 700, Santiago, Chile}
\email{claudio.caceres@unab.cl}
\author[0000-0002-1046-1500]{Cuevas-Otahola, B.}
\affiliation{Instituto de Astronom\'ia, Universidad Nacional Autónoma de M\'exico, Ciudad Universitaria, Coyoac\'an, CP 04510, Ciudad de M\'exico, M\'exico}
\email{b.cuevas.otahola@gmail.com}
\author[0000-0002-5077-6734]{Feigelson, E.D.}
\affiliation{Departments of Astronomy \& Astrophysics and of Statistics
Penn State University, University Park PA 16801}
\email{e5f@psu.edu}
\author[]{Garrod, M.D.}
\affiliation{The Cincinnati Astronomical Society, 48 Forest Ave, Wyoming, OH 45215, USA}
\affiliation{The Moeller Observatory, 48 Forest Ave, Wyoming, OH 45215, USA}
\email{matthew.garrod@me.com}
\author[0000-0001-5139-1978]{Kova{\v c}evi{\'c}, A.B.}
\affiliation{Department of Astronomy, Faculty of Mathematics, University of Belgrade, Studentski trg 16, 11000 Belgrade, Serbia}
\email{andjelka.kovacevic@matf.bg.ac.rs}
\author[0000-0002-4468-8324]{Mason, N.J.}
\affiliation{University of Kent, Canterbury, Kent, CT2 7NZ}
\email{N.J.Mason@kent.ac.uk}
\author[0009-0003-4601-8556]{Pandey, N.}
\affiliation{Departamento de Astronom\'ia, Universidad de Chile, Camino del Observatorio 1515, Las Condes, Santiago, Chile}
\affiliation{Centro de Excelencia en Astrof\'isica y Tecnolog\'ias Afines (CATA), Chile}
\email{npandey@das.uchile.cl}
\author[0009-0007-8836-881X]{Vincent, V.}
\affiliation{School of Earth Sciences, University College Dublin, Republic of Ireland}
\email{victor.vincent@icrag-centre.org}
\author[0000-0002-3481-9052]{Stassun, K.G.}
\affiliation{Department of Physics and Astronomy, University of Georgia, Athens, GA 30602, USA}
\email{keivan.stassun@Vanderbilt.Edu}
\date{2026}
\begin{abstract}
No existing catalogue can measure how planet occurrence varies with Galactic environment: where a star sits in the Milky Way, and the age, metallicity and population of the stars around it. The Vera C. Rubin Observatory can build the census that does, tens of thousands of transiting planets across the Milky Way disk, along lines of sight that Kepler never observed. We propose a dedicated, staged survey that builds this census, beginning when the ten-year LSST ends in 2036. Phase 1 observes 184 of 360 candidate Galactic-plane fields (3,600 deg$^2$) in five seasons, each in one 30-night campaign at a 6-minute cadence, with 90\% of the telescope time. Phase 2 would complete all 360 fields in about five more seasons. We simulate the survey from star counts, Kepler-derived occurrence rates, transit geometry and the LSST photometric error model, and test the period search with injected planets. Of the 117,000 transiting planets in the 360 fields that pass a detectability gate, 39\% are recovered at the correct period with a period-recovery false-discovery rate of 5\% (wrong periods and statistical false alarms): about 27,000 planets in phase 1 for fields chosen to span the disk (23,000 for an average choice of fields) and about 46,000 in the full survey. The census is dominated by giant and sub-Saturn planets around K and G dwarfs (98\% of the reference set is at least 4\,$R_\oplus$) and by periods under 4 days; M dwarfs contribute a small number of 1--4\,$R_\oplus$ planets, and Earth-size and habitable-zone planets are out of reach. All counts are conditional on Kepler occurrence rates and are upper bounds, because blends, stellar variability and red noise are not modelled. The catalogue is one of period-verified candidates; validation and mass confirmation are not claimed. A five-season first phase alone gives enough planets to begin this work, and they also bear on the origin of hot Jupiters.

\end{abstract}


\section{White Paper Information}
\begin{itemize}
    \item[] \textbf{Science Category:} Exoplanets — Transiting Exoplanet Demographics
    \item[] \textbf{Survey Type:} Dedicated post-LSST survey program, staged (phase 1: 184 fields in five seasons; phase 2: all 360 fields in about five more)
    \item[] \textbf{Observing Strategy:} 30\,s exposures at a 6-minute cadence in a single band (\emph{r} or \emph{i}), about 79 visits per field per night, nine fields interleaved, 30-night campaigns, across a single core footprint of $\sim 360$ Galactic-plane fields ($\sim 3{,}600$ deg$^2$, Galactic latitude 10°--30° from the plane, restricted to the accessible longitude range from Cerro Pachón), targeting M, K and G dwarf hosts.
\end{itemize}
\section{Scientific Motivation}
\subsection{Executive Summary} 

\textbf{The question.} Can a photometry-only survey detect a representative population of transiting planets across the Galactic disk, within the sensitivity domain modelled here, and verify their periods, without targeted follow-up? Planet occurrence is expected to depend on stellar type and on where in the Galaxy a star formed, but today's samples come from bright, nearby stars and a single line of sight, the Kepler field. A disk-wide census would measure how occurrence changes with metallicity, age and Galactic position, which we call the Galactic environment (defined in Section~\ref{science-question}). The same census also bears on a second question, the origin of hot Jupiters, because most of the planets it recovers are giants on orbits of under 10 days.

\textbf{The survey.} After the ten-year LSST ends in 2036, Rubin would observe the Galactic plane in two phases, with 30\,s exposures at a 6-minute cadence in 30-night campaigns. In phase 1, five seasons with 90\% of the observing time (Chile's right to 10\% resumes in June 2036), Rubin observes 184 fields, chosen to span longitude and latitude from a candidate list of 360 fields (3,600 deg$^2$). In phase 2, about five more seasons, it observes the remaining 176 fields and completes all 360. Each planet is found within its own campaign, which shows at least three transits, so no time is spent on targeted follow-up; a design that spent 70\% of the time on a targeted third transit of every candidate would search only 55 fields (Section~\ref{staged-design}). Phase 1 stands on its own, phase 2 is a decision for after it, and the design needs no change to the telescope or camera.

\textbf{The expected yield.} We follow each planet from the stellar population to a period-verified detection (Section~\ref{performance-evaluation}) from Kepler-derived occurrence rates, a signal-to-noise gate and an injection and recovery test. Of the 117,000 transiting planets in the 360 fields that pass the gate, 39\% are recovered at the correct period with a period-recovery false-discovery rate of 5\% (wrong periods and statistical false alarms; astrophysical false positives are not included). That is about 27,000 planets in phase 1 if the 184 fields span the disk and take the best fields in each part of it (23,000 for an average choice of fields), and about 46,000 in the full survey (Table~\ref{tab:staged}). The census is dominated by giant and sub-Saturn planets around K and G dwarfs, 98\% of the reference set being at least 4\,$R_\oplus$, and by periods under 4 days. M dwarfs give a small number of 1--4\,$R_\oplus$ planets (about 280 in phase 1 and 550 in the full survey). The census is representative of K and G dwarfs and of periods under about 10 days; M dwarfs and longer periods are thinly sampled. Earth-size and habitable-zone planets are out of scope. The same data may also reach rare systems, such as planets around white dwarfs and giant stars, circumbinary planets and brown-dwarf hosts, which do not drive the design and are not counted (Section~\ref{rare-populations}). Every count is conditional on Kepler-derived rates and is an upper bound, because blends, stellar variability and red noise are not modelled. What is recovered is a catalogue of period-verified candidates; statistical validation and mass confirmation are later steps (Sections~\ref{terminology} and~\ref{recovery-reliability}).

\textbf{Why now.} As the ELT and the TMT come online, their target lists will be best drawn from a population-representative catalog, and no other facility combines Rubin's collecting area, field of view and time baseline for disk-wide transit work (Section~\ref{why-rubin-why-now}).

\subsection{The Opportunity}

The Vera C. Rubin Observatory, with its unparalleled field of view and sensitivity, presents a unique opportunity for transformational advances in exoplanet science. The original LSST survey (operational 30 June 2026 - 30 June 2036) was optimized for a wide range of phenomena in the time-domain, but its cadence was not configured for exoplanet transit detection. This white paper proposes a dedicated post-LSST exoplanet survey — beginning after the conclusion of the original 10-year LSST program — that would implement a \textbf{flexible cadence} designed specifically for transit science, enabling multiple intra-night observations and daily coverage over targeted periods. This tailored approach gives high sensitivity to short-period planets, from ultra-short periods to about 10 days, where the simulated yield is concentrated; sensitivity falls steeply toward longer periods (Section~\ref{recovery-reliability}).

To keep the resulting exoplanet catalog robust, we count a planet only if its period is verified within Rubin's own data: at least three transits in one 30-night campaign, without reliance on external facilities (Section~\ref{period-verification}). We will employ advanced \textbf{statistical vetting and machine learning techniques} to minimize false positives and improve candidate reliability (see Section 3, Technical Description, for the specific vetting strategy). Statistical validation of the candidates, and mass confirmation of those bright enough for radial-velocity follow-up, are the natural next steps and are not part of this proposal.

While our previous work \citep{corley2026} focused on M-dwarf hosts, the envisioned survey \textbf{will expand the scope} to encompass a broad range of stellar types and of planet sizes at short orbital periods, leveraging cross-matching with Gaia and other stellar catalogs to derive precise host and planetary parameters.

By providing a large, well-characterized catalogue of exoplanets — including those inaccessible to current surveys — this project will support target selection for follow-up with upcoming facilities such as the ELT and the TMT, and will provide a Galactic-disk counterpart to Roman's bulge sample.

\subsection{The Science Question} \label{science-question}

\textbf{Can we detect, through photometry alone, a representative population of transiting exoplanets within the galactic disk, across a range of stellar spectral types and galactic locations, and verify their periods?}

The population of planets around stars in the Milky Way remains fundamentally unmapped across most spectral types and galactic environments. Existing exoplanet catalogs are dominated by targeted, biased samples — bright nearby stars, narrow fields of view, or specific stellar populations — leaving the diversity of planetary systems across the galactic disk largely unconstrained.

For the purposes of this paper we define a “representative” disk-wide exoplanet population as one whose inferred occurrence rates, after modeling photometric completeness and transit probability, reproduce the underlying planet-host star demographics in bins of stellar spectral type, distance, and galactic position with uncertainties limited primarily by photon statistics rather than by incomplete coverage or unmodeled selection effects. This definition applies within the survey's modelled sensitivity domain, which is primarily short-period planets (under about 10 days), mostly giant and sub-Saturn planets, around K and G dwarfs (Section~\ref{recovery-reliability}). It does not extend to long-period planets, to Earth-size planets or to most M-dwarf planets.

\textbf{Terminology.} \label{terminology} We use three words for three different standards. A planet is \emph{recovered} when the period found in simulated data is within 1\% of the injected period; in real data the corresponding product is a \emph{period-verified candidate}, a signal that repeats at a fixed period in at least three transits within one campaign (Section~\ref{period-verification}). A planet is \emph{statistically validated} when its probability of being a false positive has been shown to be small, without a second detection method. A planet is \emph{confirmed} when it has been found by a second, independent method, typically a radial-velocity measurement that also gives its mass and rules out stellar companions. NASA's usage is similar: a planet is ``confirmed'' when a second detection method finds it, and ``validated'' when it has received enough scrutiny, by the same method with different telescopes, to be judged more than 99 percent likely to be a planet.\footnote{\url{https://science.nasa.gov/solar-system/10-steps-to-confirm-a-planet-around-another-star/}} The products of this paper are recovered planets and period-verified candidates. We do not claim validation or confirmation, and we say in Section~\ref{recovery-reliability} what each would need.

\textbf{Galactic environment.} By Galactic environment we mean where a star sits in the Milky Way (its distance from the Galactic centre and its height above the plane) and the stellar population it belongs to: thin or thick disk, with the age, metallicity and $\alpha$-element abundance that go with it. Models of the Galactic population predict that the frequency of planet types changes with position in the Galaxy \citep{padois2025} and estimate how many planets PLATO will detect around thin-disk, thick-disk and halo stars \citep{boettner2024}. In the Kepler field, where the stellar properties are known from Gaia, the demographics of small planets already depend on stellar mass and age \citep{berger2020}. Gaia Data Release 3 gives the chemical cartography that places stars in these populations \citep{gaiarecio2023}, but only for stars much brighter than most of the hosts of this survey; for the fainter hosts, metallicity and age proxies will have to come from photometry, Galactic position and later spectroscopy. The counted sample of this paper is of main-sequence dwarfs (Section~\ref{recovery-reliability}); planets around white dwarfs and giants, and in multiple systems, may be reached by the same data but are not part of the design (Section~\ref{rare-populations}).

This survey that is explicitly designed to be disk-wide and spanning a range of stellar spectral types and galactic environments is scientifically transformative because planet occurrence is expected to depend on both stellar properties and where the star formed in the Milky Way. The local, targeted, bright-star dominated exoplanet samples we have today are strongly shaped by selection effects: they favor nearby, relatively metal-rich, kinematically similar stellar populations and under-sample regions with different star formation histories and metallicity gradients. A period-verified census across the galactic disk enables robust measurements of how planet occurrence varies with metallicity and age proxies (tied to galactic radius and height), testing whether planet formation follows simple local trends or instead reflects broader, environment-dependent formation pathways. Such a test also needs accurate host-star characterization (radii, temperatures, metallicities, distances and, where possible, ages), so that genuine Galactic variations in planet occurrence can be separated from differences between stellar populations and from selection effects. Cross-matching with Gaia and other stellar catalogues will supply these quantities for the brighter hosts, and the strength of any conclusion will depend on how well they are known for the fainter ones.

\textbf{A second goal: the origin of hot Jupiters.} Hot Jupiters, giant planets with periods under about 10 days, may form in place, migrate through the disk, or be delivered by high-eccentricity migration, and no one channel explains all of them \citep{dawson2018,fortney2021}. Two recent results tie the question to the Galactic environment: the age dependence of hot-Jupiter frequency, a broken age--frequency relation, suggests that about 40\% form late, on billion-year timescales \citep{chen2026}, and the tide of the Galaxy acting on old wide binaries may deliver a substantial share of them \citep{grishin2026}. In the model of this paper, 39,600 of the 45,500 planets recovered in the full survey (87\%; about 23,500 of the 27,000 in phase 1 for fields that span the disk) are 8\,$R_\oplus$ or larger with periods under 10 days. A census of that size, with host ages, metallicities and binarity from Gaia where they can be measured, would measure how the occurrence of hot Jupiters changes with Galactic position, metallicity and age proxies. It cannot measure eccentricities or spin-orbit angles, which need radial velocities, so it constrains the origin of hot Jupiters through demographics only. The count is conditional on Kepler occurrence rates, like every other number in this paper.

\textbf{The M-dwarf sample.} The model also predicts a small number of 1--4\,$R_\oplus$ planets around M dwarfs: 2,608 transiting planets in the reference set, from Kepler occurrence rates \citep{dressing2015}, of which about 280 are recovered in phase 1 and 550 in the full survey (Table~\ref{tab:operatingpoints}). It is the most novel part of the census, since no existing survey provides it at these distances, but it is small and it is the first part to be lost if the detection threshold rises.

\subsection{The Current Landscape and the Gap that Rubin Fills}

Prior surveys have transformed our understanding of exoplanet demographics, but each carries limitations that leave most of the Milky Way unprobed:

\begin{itemize}
\item
  \textbf{Kepler} surveyed only $\sim0.25\%$ of the sky,
  largely outside the galactic disk\citep{tu2022}.
\item
  \textbf{TESS} is restricted to bright, nearby stars (down to r
  $\sim12$ mag), and thus systematically excludes the
  fainter, more distant, and more numerous stellar populations that
  dominate the disk\citep{powell2022}.
\item
  \textbf{Microlensing surveys} (Rubin and Roman) are powerful but are
  primarily concentrated on the galactic bulge\citep{terry2026}, and by their nature do
  not yield the repeated, time-resolved orbital information that fixes a
  planet's period. A dedicated transit survey delivers the orbital
  periods and ephemerides that microlensing cannot, extending the census
  beyond the bulge to the full diversity of galactic environments.
\end{itemize}

Although previous missions have detected thousands of exoplanets, the confirmed catalog remains tiny compared to the number of planets expected in the Galaxy. Moreover, the surveys are only complete for a relatively limited region of (stellar type, planet size, orbital period, and distance), so planets around most stars—especially for Earth-size/sub-Neptune sizes at longer periods—remain largely unprobed through 2036.

\subsection{Why Rubin, Why Now?} \label{why-rubin-why-now}

The Vera C. Rubin Observatory's Simonyi Survey Telescope uniquely
combines an unparalleled collecting area (A), an exceptionally wide
field of view ($\Omega$), and a decade-long time baseline (T). The resulting A·$\Omega$·T product is unmatched by any facility expected to be operating until 2036. Only Rubin can repeatedly monitor millions of stars across the galactic disk with the cadence and photometric precision necessary to detect transiting exoplanets and verify their periods at population scale.

The timing is not incidental. As extremely large ground-based observatories (e.g., ELT, TMT) come
online, a comprehensive, unbiased census of short-period (hot) planets from Rubin is
urgently needed to inform and optimize their science strategies. Target
lists for atmospheric characterization and follow-up mass measurements of short-period planets on these next-generation facilities will be most effective if drawn from a statistically complete, population-representative catalog, not from the biased samples available today. No dedicated facility with Rubin's A·$\Omega$·T for disk-wide
transit work through 2036, and no dedicated space-based
transit mission covering this scope and timeline exists either.

\subsection{Broader Connections and Synergies}

This program connects directly with the ongoing \textbf{Roman/Rubin
collaboration} on exoplanet research in the galactic bulge, extending
those methods to the broader Milky Way disk. The census complements the facilities below (Table~\ref{tab:facilities}). It differs from them in sampling the faint stars of the Milky Way disk over thousands of square degrees, where they sample bright stars, a few square degrees of the bulge, or give no transits at all.

\begin{table}[!ht]
\centering
\small
\caption{This survey compared with other facilities. Counts for Kepler, K2 and TESS are confirmed planets in the NASA Exoplanet Archive; the Roman figure is a prediction. The counts for this survey are simulated recoveries, not confirmed planets.}\label{tab:facilities}
\begin{tabular}{@{}>{\raggedright\arraybackslash}p{0.14\textwidth}>{\raggedright\arraybackslash}p{0.38\textwidth}>{\raggedright\arraybackslash}p{0.40\textwidth}@{}}
\toprule
\textbf{Facility} & \textbf{Status and scale} & \textbf{Relation to this survey} \\
\midrule
Kepler and K2 & Ended. 2,787 and 550 confirmed planets \citep{nexsci2026}; Kepler covered about 0.25\% of the sky \citep{tu2022}. & Mostly lines of sight outside the Galactic plane; phase 1 of this survey covers about 1,800 deg$^2$ and the full survey 3,600 deg$^2$. \\
TESS & Operating. More than 1,000 confirmed planets and about 4,800 candidates not yet confirmed \citep{nexsci2026}; bright, nearby stars. & Hosts fainter and more distant than the $r\sim12$ limit of TESS, in the Galactic disk. \\
Roman, Galactic Bulge Time Domain Survey & Launched on 30 August 2026; formal operations are expected to begin in early 2027 (about 1 January). Predicted yield of about 60,000 to 200,000 transiting planets in about 2 deg$^2$ of the bulge, observed in the near infrared \citep{wilson2023}. & Bulge against disk: the same kind of census in a different Galactic environment, so the two samples can be compared. \\
PLATO & Scheduled to launch in April 2027. Designed for small planets, down to below 2 R$_\oplus$, around bright stars brighter than 11 mag \citep{rauer2025}. & Bright against faint hosts. PLATO targets the stars that follow-up facilities can measure best; this survey samples the fainter stars that make up most of the disk. \\
Gaia & DR4 released on 2 December 2026; DR5 not before the end of 2030. Astrometry and stellar parameters. & Host-star characterisation and parallaxes for validation inputs. Gaia has stopped observing, so it does not confirm candidates. \\
ELT with ANDES, and TMT & ELT operations in 2030, with ANDES installed in the mid-2030s. & Radial velocities for the brighter hosts: 7.1\% of the recovered planets in the model have hosts brighter than $r=18$ (Figure~\ref{fig:recoveredcells}). \\
\bottomrule
\end{tabular}
\end{table}

In simulation, phase 1 alone recovers 23,400 planets, against the more than 6,000 confirmed planets of all kinds known today. The two numbers are not the same kind of quantity: a recovered planet is a period-verified candidate, and we do not claim that any of the recovered planets is confirmed (Section~\ref{recovery-reliability}).

\subsection{Refined Scientific Framing} \label{refined-scientific-framing}

The yield and recovery analysis in Section 4 (Performance Evaluation) shapes the headline claim, and it is worth stating plainly here. All numbers are conditional on Kepler-derived occurrence rates and are reference values for a fiducial population, not predictions of what Rubin will find.

\textbf{Primary deliverable:}
A reliably recovered, period-verified sample of transiting planets across the Galactic disk: 39\% of the 117,000 planets of the reference set, recovered at the correct period at a period-recovery false-discovery rate of 5\% (Table~\ref{tab:operatingpoints}). Phase 1, 184 of the 360 fields, gives about \textbf{27,000 planets} if the fields span the disk and about 23,000 for an average choice; the full survey of all 360 fields gives about \textbf{46,000} (Section~\ref{staged-design}). At a false-discovery rate of 10\% the counts are about 35,000 and 60,000. The sample is dominated by giant and sub-Saturn planets around K and G dwarfs: 98\% of the reference set is 4\,$R_\oplus$ or larger. How occurrence changes with stellar age, metallicity and Galactic environment is largely unmeasured, and a sample of this size, spanning the disk, would measure it for giant planets directly. The Kepler field samples a single line of sight. The sample is representative of K and G dwarfs and of periods under about 10\,d; M dwarfs and longer periods are thinly sampled (Section~\ref{staged-design}).

\textbf{Secondary deliverable:}
A sample of 1--4\,$R_\oplus$ planets around the brightest M dwarfs: 2,608 planets in the reference set, of which about 280 are recovered in phase 1 (average fields) and about 550 in the full survey. It is small, but it is a sample that no existing survey provides at these distances, and it extends the demographics of small planets to a different Galactic environment.

\textbf{Explicitly out of scope:} Earth-size planets and habitable-zone terrestrial planets around any host class. The signal-to-noise gate removes essentially all Earth-size planets (1 of 4.0 million transiting 1--1.5\,$R_\oplus$ planets around M dwarfs passes), and the model does not yet compute a habitable-zone yield. The Earth-analog-around-Sun-like-star search is the explicit target of purpose-built future missions (see Performance Evaluation, Section 4, for the precision analysis supporting this scope decision).

\subsection{Beyond the Main Sample: Rare and Exotic Populations} \label{rare-populations}

The survey is designed for the discovery of transiting planets around M, K and G dwarfs, and it may also be sensitive to rarer stellar and planetary systems. These include planets orbiting white dwarfs, planets orbiting giant and evolved stars, circumbinary planets and other planets in binary-star systems, brown-dwarf hosts, eclipsing binaries, and other uncommon configurations. Such systems are not expected to contribute substantially to the planet yield, and they do not drive the survey design, field selection, cadence or performance metrics. They offer unique scientific opportunities (Table~\ref{tab:rare}). Unusual transit durations, morphologies and timing variations could be flagged for specialized analysis, without changing the baseline survey strategy or the yield calculations.

\begin{longtable}[]{@{}>{\raggedright\arraybackslash}p{0.2\textwidth}>{\raggedright\arraybackslash}p{0.55\textwidth}>{\raggedright\arraybackslash}p{0.17\textwidth}@{}}
\caption{Rare and exotic populations that the survey may reach. None is included in the yield estimates of this paper.} \label{tab:rare} \\
\toprule
\textbf{Population} & \textbf{Science opportunity} & \textbf{Status of the estimate} \\
\midrule
\endhead
Planets around white dwarfs & A probe of planetary survival through post-main-sequence stellar evolution. Transits last only minutes, so detection depends on cadence. & Not modelled \\
Planets around giant and evolved stars & The effect of stellar evolution on planetary architectures. & Not modelled \\
Circumbinary planets and planets in binary systems & Tests of planet formation and dynamical stability in environments unlike those around single stars. & Not modelled \\
Brown-dwarf hosts & Constraints on formation pathways across a wide range of masses, bridging the boundary between stellar and planetary systems. & Not modelled \\
Eclipsing binaries & Astrophysical laboratories in their own right, and a source of false positives that need careful vetting (Section~\ref{filter-strategy}). & Not modelled \\
\bottomrule
\end{longtable}

The occurrence rates and detectability of many of these populations are poorly constrained, so robust yield predictions are difficult to make and are not part of the primary performance estimates. Their sensitivity also depends on the cadence and on the host types searched, which have not been tested for these classes. Instead, candidate systems identified by the standard detection pipeline would be flagged for specialized analysis and follow-up observations (Section~\ref{aiml-role}). This keeps the survey focused on a robust and predictable planet census while preserving the opportunity for transformative discoveries among rare and unexpected populations.

\section{Technical Description}

\subsection{Operational Requirements}

The search for transiting exoplanets with Rubin requires \textbf{no changes to the Simonyi Survey Telescope, its camera, or other hardware}. The requirement is operational: Rubin must support increased flexibility in cadence and sky coverage to enable multiple nightly exposures across the target footprint of the Milky Way disk.

Baseline cadence: 30\,s exposures at a 6-minute cadence on each 9.6-square-degree field through the dark night (about 79 visits per field per night), with nine fields interleaved in each cycle, for 30-night campaigns; each field is observed in one campaign. The full specification is in Section~\ref{the-operational-ask} and the schedule in Section~\ref{schedule-extension}. This strategy is designed to coexist with whatever other post-LSST science programs Rubin ultimately adopts alongside it; the mix of programs sharing Rubin's post-2036 time is still being determined through the Rubin2036 and Astro2030 processes (see Section 5.2):

\begin{itemize}

\item
  Phase 1: 184 fields searched in five seasons, chosen from a 360-field candidate list
\item
  Phase 2 (decided after phase 1): the remaining 176 fields in about five further seasons
\item
  Nine fields observed together in each 30-night block
\item
  Compatible with whatever coordinated observation plan is adopted for Rubin's post-LSST era
\end{itemize}

\subsection{Readiness and Prior Testing}

No preliminary data release was required for this science case to be considered viable — and by the time this survey would begin (2036), the complete 10-year LSST dataset will already be public. Preliminary testing supports feasibility:

\begin{itemize}
\item
  Testing with \textbf{ALeRCE} alert data \citep{sanches-saez2021}.
\item
  Successful cross-matching of Rubin precursor data with \textbf{Gaia
  DR3} \citep{gaia2023}.
\end{itemize}

These tests indicate that the necessary photometric precision, cadence, and source-matching performance are achievable. More testing can now be performed on the full LSST archive (2026–2036) rather than waiting for early data releases — specifically, time-series photometric quality and Gaia cross-match completeness throughout the complete survey baseline.

\subsection{Core Strategy: One Cadence, Interleaved Fields} \label{core-strategy}

Rubin's 8.4\,m aperture (6.5\,m effective), 9.6\,deg$^2$ field of view and rapid-cadence infrastructure are, on their face, a poor match for most dedicated exoplanet transit surveys, which typically favor smaller telescopes with wider sky access. The \emph{interleaved multi-field} approach developed here sidesteps that limitation: the telescope cycles through a group of fields, visiting each with a 30\,s exposure every few minutes, so that each field is sampled densely enough to resolve transits while the group as a whole fills the telescope's time.

The baseline design uses one cadence for every field, 6 minutes. Transit duration scales with stellar radius and orbital period, so the number of points in a transit depends on the stellar type (Table~\ref{tab:cadence-by-class}). The shortest transits, around late M dwarfs, still contain at least three points at a 6-minute cadence, which is the minimum the detectability gate of Section~\ref{survey-yield-derivation} requires; K and G dwarfs have tens of points.

\begin{longtable}[]{@{}lccc@{}}
\caption{Transit duration and number of points in transit at the baseline 6-minute cadence, by stellar type. The durations are typical values for each stellar type.} \label{tab:cadence-by-class} \\
\toprule
\textbf{Stellar type} & \textbf{Typical transit duration} & \textbf{Points in transit} & \textbf{Role} \\
\midrule
\endhead
Late M (M4--M9) & 20--40 min & 3--7 & primary \\
Early-mid M (M0--M4) & 40--80 min & 7--13 & primary \\
K dwarfs & 1.5--3 h & 15--30 & primary \\
G dwarfs (Sun-like) & 2.5--5 h & 25--50 & primary \\
F dwarfs and hotter & 3--8+ h & --- & excluded \\
\bottomrule
\end{longtable}

\textbf{Stars hotter than G dwarfs are excluded as a primary target class,} because their transits are long, their transit depths are shallower (larger stellar radius), and they are intrinsically rarer in a magnitude-limited volume. If a clean transit signal shows up for an F or A star in the data, it will be flagged and followed up, but fields will not be designed around such stars. Deliberate survey design therefore concentrates on M, K and G dwarfs. The model finds the sample to be dominated by giant and sub-Saturn planets around K and G dwarfs, with a small sample of 1--4\,$R_\oplus$ planets around the brightest M dwarfs (Section~\ref{refined-scientific-framing}).

\textbf{A coarser cadence is an open design option.} Giant planets around K and G dwarfs produce transits of several hours, which a 6-minute cadence samples more finely than the detection needs. A coarser cadence interleaves more fields in the same cycle and so searches more of them in the same time. We tested this in the allocation model (Table~\ref{tab:cadence-sweep}), keeping every other assumption fixed. The number of planets seen in three or more complete transits within their campaign rises by 28\% at a 9-minute cadence and by 59\% at 12 minutes, because five seasons then reach 266 and all 360 fields, but the gain comes entirely from K and G dwarfs: the M-dwarf planets fall from 461 at 6 minutes to 303 and then 225. At 18 minutes the count falls again (all 360 fields are searched in 3.3 seasons) as the transits of the faintest hosts are lost. The result is a trade between the number of planets and the M-dwarf sample, the same trade as in Section~\ref{staged-design}. It is not an established improvement. The injection and recovery test of Section~\ref{recovery-reliability} was run only at 6 minutes; a coarser cadence puts fewer points in each transit and will lower the recovery and reliability, which the allocation model does not include. A design with a 6-minute cadence for M-dwarf-rich fields and a coarser cadence for the others has not been evaluated. We keep the uniform 6-minute cadence as the baseline because it is the one that has been tested. We do not designate any row of Table~\ref{tab:cadence-sweep} as the preferred design. The choice is a trade between the number of planets and the M-dwarf sample, it depends on the recovery tests still to be done at other cadences, and it will have to be made together with the other science cases that compete for the same observing time, a process to be defined during the Rubin2036 workshop.

\begin{longtable}[]{@{}rrrrr@{}}
\caption{Effect of the cadence on the allocation model (90\% of the observing time, five seasons, no targeted follow-up, no simulated recovery). Fields interleaved is the number of fields that fit in one cadence cycle at 40\,s per pointing. Planets are those seen in three or more complete transits within their own 30-night campaign; for 12 and 18 minutes all 360 fields are searched, in the number of seasons shown, and the count stops growing.} \label{tab:cadence-sweep} \\
\toprule
\textbf{Cadence (min)} & \textbf{Fields interleaved} & \textbf{Fields searched} & \textbf{Planets} & \textbf{M-dwarf planets} \\
\midrule
\endhead
3 & 4 & 82 & 13,300 & 647 \\
6 (baseline) & 9 & 184 & 24,100 & 461 \\
9 & 13 & 266 & 30,900 & 303 \\
12 & 18 & 360 (4.9 seasons) & 38,300 & 225 \\
18 & 27 & 360 (3.3 seasons) & 33,500 & 64 \\
\bottomrule
\end{longtable}

\subsection{Field Selection and Footprint} \label{field-selection-and-footprint}

\textbf{Candidate footprint: 360 Galactic-plane fields in a single core footprint, searched in two phases, 184 fields in phase 1 and the remaining 176 in phase 2.}

A larger, multi-tier footprint of lower-priority fields (1,500--2,000 fields, $\sim$ 14,400--19,200 deg$^2$) is not proposed here; it remains a candidate for a possible later white paper, to be pursued only if warranted by results from this core survey (see Section 5.2).

\begin{figure}[ht]
\centering
\includegraphics[width=\columnwidth]{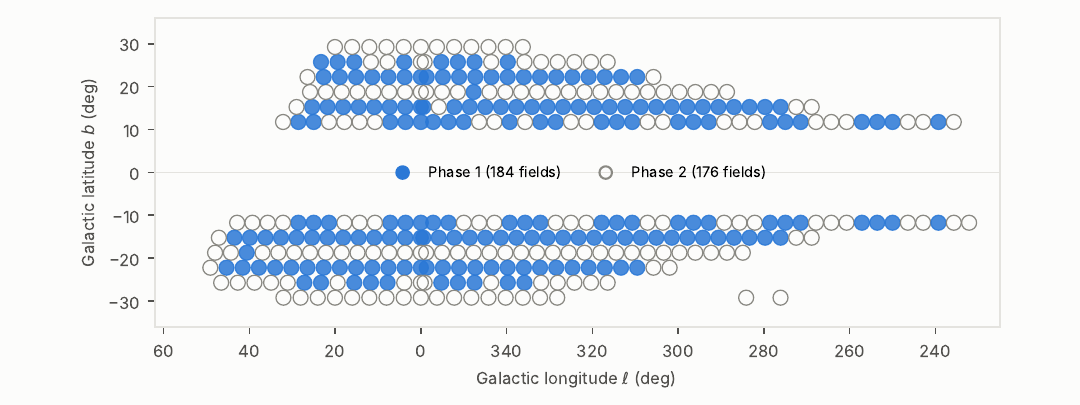}
\caption{The 360 candidate fields in Galactic coordinates. Each circle has the area of one Rubin field (9.6 deg$^2$). Filled circles are the 184 fields of phase 1 in the spread selection (richest fields in each part of the footprint, Section~\ref{staged-design}); open circles are the 176 fields of phase 2. Longitude increases to the left; the accessible range runs from $\ell=200^\circ$ through $0^\circ$ to $60^\circ$.}
\label{fig:fieldmap}
\end{figure}

Rubin's FOV is 9.6 deg$^2$; $\sim$ 360 fields cover roughly 3,600 deg$^2$. Fields target the galactic plane at galactic latitude roughly 10° to 30 ° from the plane — chosen, as in the original design, to avoid the worst stellar crowding/blending near the true midplane (within $\sim$ 5° of it) while retaining high stellar density relative to the galactic poles. Within that band, the candidate list consists of the highest-density fields.
Not all galactic longitudes are accessible from Cerro Pachón. The declination of a field is determined by where it sits along the galactic plane, and roughly the outer third of the plane — approximately galactic longitude $\ell$ (measured eastward from the direction of the galactic center) of 60° to 200° (the disk toward Perseus, Cassiopeia, and the anti-center) — sits far enough north that it never clears a usable altitude ($\sim$ 30°) from a site of latitude -30°; some of this range is effectively unobservable from Chile at any time of year. The footprint must therefore be restricted to the accessible range, roughly $\ell = 200^\circ$ to $360^\circ$ and $0^\circ$ to $60^\circ$, that is, from $\ell = 200^\circ$ through the galactic center at $\ell = 0^\circ$ to $\ell = 60^\circ$ (towards Carina/Centaurus/Vela). This works in the core footprint's favor: the accessible range already overlaps with the highest-density inner-disk fields this survey prioritizes, so the exclusion likely costs less than it would for a naive full-plane design.
Rubin's location at Cerro Pachón ($\sim$ 30° latitude) favors southern and equatorial fields. This is complementary rather than redundant with TESS, whose continuous viewing zones sit at the ecliptic poles — meaning Rubin's low-latitude fields are largely non-overlapping with both TESS and Kepler/K2's original field.
The 360 fields are the candidate list (Figure~\ref{fig:fieldmap}). Capacity limits the first five seasons to 184 of them at the baseline 6-minute cadence (other cadences change the number; Table~\ref{tab:cadence-sweep}). Phase 1 searches 184 fields, chosen to span the accessible Galactic longitude and latitude range and to take the richest fields in each part of it, and phase 2 searches the remaining 176 (Section~\ref{staged-design}).

A 90\% share of Rubin's observing time is assumed over both phases of the survey (about ten seasons); the remaining 10\% is not a rough placeholder — under the 2008 AURA/Universidad de Chile agreement, Chilean astronomers' standing right to claim 10\% of observing time on foreign-built Chilean telescopes was suspended for 10 years from LSST's operational start (30 June 2026) and resumes automatically on June 30, 2036 — precisely when this survey would begin. The 90/10 split directly reflects that entitlement.

\subsection{Cadence Mechanics: The Interleaving Rule} \label{cadence-mechanics}

The operational backbone of the scheduler is a single rule. Each pointing requires 40\,s of telescope time, a 30\,s exposure plus about 10\,s for slew and readout. Visiting every field once per cadence interval $c$ allows

\[
N_{\mathrm{fields}} = \left\lfloor \frac{60\,c}{40} \right\rfloor
\]

fields to be interleaved, with $c$ in minutes. At the baseline cadence of 6 minutes this gives nine fields; at 12 minutes, eighteen (Table~\ref{tab:cadence-sweep}). A dark night of 7.9\,h then gives each field about 79 visits, and a 30-night campaign on one field requires 2,377 pointings.

\textbf{Period verification inside the campaign.} The campaign alone provides the transits that fix a planet's period. In the allocation model a planet that shows three or more complete transits within its 30-night campaign needs no further observation, and is counted as period-verified (Section~\ref{period-verification}). A planet with fewer transits in its campaign could be given a targeted visit on the predicted window of a further transit, with a margin of 20 minutes on each side at a 6-minute cadence (the ``coarse'' standard of the model). That is an option and not part of the baseline; Section~\ref{staged-design} gives its cost in fields and planets.

\subsection{Filter Strategy: Vetting False Positives} \label{filter-strategy}

Distinguishing genuine transits from false positives matters for any catalogue, whatever its standard of confirmation. Stellar activity (spots, flares) and blended eclipsing binaries are the primary false-positive sources, and Rubin's six-filter system (\emph{ugrizy}) is well suited to disambiguate them:

\begin{itemize}
\item
  A genuine transiting planet produces a \textbf{wavelength-independent transit depth} (to first order, modulo limb-darkening and Rayleigh scattering effects at blue wavelengths for very close-in gas giants).
\item
  A \textbf{starspot-crossing event or stellar activity artifact} produces a \textbf{wavelength-dependent depth} (spots are cooler, so their contrast is much higher in blue \emph{g} than in red \emph{i/z}).
\item
  A \textbf{blended eclipsing binary} often shows depth \emph{and} shape inconsistencies across bands, especially where the two blended stars have different colors.
\end{itemize}

\textbf{Proposed allocation.} Discovery campaigns are observed in a single band, \emph{r} or \emph{i}, which gives the best throughput and the least sensitivity to weather and moon, and this is what the model assumes. A colour check then needs either a share of the campaign's pointings in a second band or targeted multi-band visits to the best candidates. Both cost telescope time and neither is in the baseline; the allocation model puts a price on any such share (Table~\ref{tab:followup}: 10\% of the pointings costs about 5\% of the planets). For M dwarfs the second band should be \emph{i} or \emph{z}, since M dwarfs are very faint in \emph{g} and \emph{u}; \emph{u} is not useful for cool-star transit work, and \emph{y} can be held in reserve for flare monitoring on M dwarfs outside transits.

Two limits apply. The model costs every point as an \emph{r}-band pointing and does not include a filter split in either the signal-to-noise ratio or the cost. And the hosts that matter most for the sample are faint ($r\sim$ 21--25), where a \emph{g}-band point is too noisy to measure a depth by itself, so a blue check will work for the brighter hosts only.

\subsection{Period Verification: Three Transits in the Campaign} \label{period-verification}

A planet is counted as \textbf{period-verified} when its signal repeats at a fixed period in at least three transits within one 30-night campaign. The recovery tests of Section~\ref{recovery-reliability} apply this through a minimum number of events: at the 5\% operating point a detection needs at least four events, each with at least three in-transit points; at 10\% and 20\% it needs three and two (Table~\ref{tab:operatingpoints}). The allocation model uses the stricter standard of three \emph{complete} transits, each with ingress, body and egress, and the two agree within 4\% in the planet counts (Section~\ref{staged-design}).

\textbf{Minimum baseline.} Three transits span two orbital periods, so a campaign with a 29.3-day baseline can verify periods up to about 14.65 days, and in practice far fewer, because the data exist only at night (Section~\ref{recovery-reliability}). For the periods that dominate the sample (93\% of the planets have $P<4$\,d in the allocation model) a campaign contains many transits; planets with $P>6$\,d are under 2\% of the sample.

\textbf{What the standard establishes.} Three transits with a consistent depth show that a transit-like signal repeats at a fixed period. They do not measure a planet's mass and do not exclude every false positive: a blended eclipsing binary can also repeat on schedule with similar depth, and a single-band campaign has no colour check. The catalogue is therefore one of period-verified candidates. Statistical validation, which gives each candidate a false-positive probability, and mass confirmation are follow-up steps (Section~\ref{recovery-reliability}). Period verification is the standard that can be applied to the faint stars Rubin reaches, where radial-velocity follow-up is generally out of reach.

\subsection{AI/ML Role} \label{aiml-role}

This science case does not depend on AI/ML for its core feasibility.
However, continued partnership with \textbf{ALeRCE}, whose ML-driven alert
classification pipeline\citep{sanches-saez2021}, will improve candidate
identification and triage efficiency. The same pipeline would flag candidates from the rare and exotic populations of Section~\ref{rare-populations} for specialized analysis and follow-up.

\section{Performance Evaluation} \label{performance-evaluation}

\subsection{Success Metrics and Figures of Merit} \label{success-metrics-and-figures-of-merit}

\textbf{Primary benchmark:} the number of planets recovered at the correct period for a stated completeness and false-discovery rate (Section~\ref{recovery-reliability}, Table~\ref{tab:operatingpoints}): about 27,000 in phase 1 and 46,000 in the full survey at a false-discovery rate of 5\% (39\% of the reference set in the searched fields). This is conditional on Kepler-derived occurrence rates and is a reference value, not a prediction of what Rubin will find.

\textbf{Standard metrics:}

\begin{itemize}
    \item Number of planets recovered at the correct period, with completeness and false-discovery rate
    \item Number of period-verified candidates (at least three transits in one campaign; Section~\ref{period-verification}), by phase
    \item Diversity of stellar spectral types sampled
\end{itemize}

\textbf{Discovery-potential metrics:}

\begin{itemize}
    \item Identification of rare or unexpected planetary systems (e.g., planets around white dwarfs and giant stars, circumbinary planets, planets around unusual stellar populations)
    \item Enabling robust, population-level simulations beyond the reach of Kepler or TESS
\end{itemize}

\subsection {\textbf{Estimating the Number of Detectable Exoplanet-Hosting Stars by Rubin}} \label{estimatingdetectables}

\textbf{A. Total Number of Stars in the Milky Way}

\begin{itemize}
    \item Lower estimate: $1\times10^{11}$ (100 billion)
    \item Upper estimate: $4\times10^{11}$ (400 billion)
\end{itemize}

\textbf{B. Distribution by Stellar Class}

\begin{itemize}
    \item M-dwarfs: $\sim 70\%$
    \item K-dwarfs: $\sim 12\%$
    \item G-dwarfs: $\sim 8\%$
    \item F/A/B/O: $\sim 10\%$ (combined; but much less for A/B/O individually)
\end{itemize}

\begin{longtable}[]{@{}llll@{}}
\caption{Stellar Populations by Class} \label{tab:stellarpopulations} \\
\toprule
\textbf{Stellar Class} & \textbf{Fraction} & \textbf{100B Case} & \textbf{400B Case} \\
\midrule
\endhead
M & 0.70 & 70B & 280B \\
K & 0.12 & 12B & 48B \\
G & 0.08 & 8B & 32B \\
F+others & 0.10 & 10B & 40B \\
\bottomrule
\end{longtable}
\textbf{C. Stars Observable by Rubin (Magnitude Limits)}
Rubin’s single-visit depth (r24.5) and coadded depth (r27.5) is great for faint stars, but for high-cadence transit work, we will be conservative and use the single-visit depth: r$\sim$24.5.

\begin{itemize}
    \item M-dwarfs: Most M-dwarfs are faint; detectable out to a few kpc.
    \item K/G-dwarfs: brighter, more observable, but less numerous.
    \item Observable fraction: Typical estimates: 1–2\% of all Milky Way stars are within reach for detailed photometric work (r$\leq$24.5). In the Galactic plane, crowding and dust will further reduce this.
\end{itemize}

\textbf{Accounting for Weather, Seeing, \& Crowding}

\begin{itemize}
    \item Weather: Typical Chilean site: $\sim$70\% usable nights.
    \item Seeing: Rubin median seeing $\sim$0.7–0.8 arcsec, degrades in poor conditions. 
    \item Crowding: In the plane, crowding reduces the effective number of resolved stars—maybe by 30–50\%.
\end{itemize}

\textbf{Calculation for Observable Stars}

Step-by-step estimate for the maximum Rubin could reach, per stellar class:
\begin{itemize}
\item[]\textbf{Step 1}: Use 1\% of all stars as a rough upper limit for those bright enough and uncrowded enough for time-series work.

\begin{itemize}
    \item For 100B: $1\times10^{9}$ stars 
    \item For 400B: $4\times10^{9}$ stars
\end{itemize}

\item[]\textbf{Step 2}: Adjust for weather (70\%):

\begin{itemize}
    \item $1\times0.7\times10^{9}$ = $7\times10^{8}$
    \item $4\times0.7\times10^{9}$ = $2.8\times10^{9}$
\end{itemize}

\item[]\textbf{Step 3}: Adjust for crowding using 50\% loss in plane):

 \begin{itemize}
    \item $7\times0.5\times10^{8}$ = $3.5\times10^{8}$
    \item $2.8\times0.5\times10^{9}$ = $1.4\times10^{9}$
\end{itemize}

\item[]\textbf{Step 4}: Assign to stellar classes:
\begin{longtable}[]{@{}llll@{}}
\caption{Observable Stars by Class} \label{tab:observablepopulations} \\
\toprule
\textbf{Type} & \textbf{Fraction} & \textbf{100B Case} & \textbf{400B Case} \\
\midrule
\endhead
M & 0.70 & $2.45\times 10^8$ & $9.8\times 10^8$ \\
K & 0.12 & $4.2\times 10^7$ & $1.68\times 10^8$ \\
G & 0.08 & $2.8\times 10^7$ & $1.12\times 10^8$ \\
\bottomrule
\end{longtable}
 
\item[]\textbf{Step 5}: The percentage of stars with planets that are detectable (transiting) planets:

Geometric transit probability: ~1–2\% (depends on period and star radius; use 1.5\% as average)

Fraction with planets: Most M/K / G-dwarfs have at least one planet; for short periods ($\leq$30 days), the occurrence rates are high for M / K-dwarfs (50–80\%), lower for G-dwarfs ($\sim$20–40\%). For an upper bound, use 50\%.

\item[]\textbf{Step 6}: Multiply the results of Step 4 by planet occurrence and transit probability from Step 5:

Number of detected transiting planets = Stars $\times$ Planet fraction $\times$ Transit probability

For M-dwarfs (100B case):

2.45$\times 10^{8} \times 0.5 \times 0.015= 1.8 \times 10 ^6$
 
 For K-dwarfs (100B case):

4.2$\times 10^{7} \times 0.4 \times 0.015= 2.52 \times 10 ^5$
 
 For G-dwarfs (100B case):

2.8$\times 10^{7} \times 0.2 \times 0.015= 8.4 \times 10 ^4$

\begin{longtable}[]{@{}llll@{}}
\caption{Summary of Stars Estimated to Have Observable Planets} \label{tab:observablesummary} \\
\toprule
\textbf{Stellar Class} & \textbf{Estimated Observable Stars} & \textbf{With planets} & \textbf{With transiting planets} \\
\midrule
\endhead
M & $2.45\times10^8$ & $1.23\times10^8$ & $1.8\times10^6$ \\
K & $4.2\times10^7$ & $1.68\times 10^7$ & $2.5\times 10^5$ \\
G & $2.8\times10^7$ & $5.6\times 10^6$ & $8.4\times 10^4$ \\
\bottomrule
\end{longtable}
 
The maximum number of potentially detectable transiting exoplanets by Rubin is thus of order 2 million for M-dwarfs, 250,000 for K-dwarfs, and 84,000 for G-dwarfs. The 400B case would multiply these by four.

This is a ceiling on the scale of the Galactic population, a sanity check; it is not an input to the yield in Section~\ref{survey-yield-derivation}.

Caveats: This is a gross upper limit. Actual yields will be lower due to (1) photometric noise, (2) blending/crowding, (3) duty cycle, (4) data gaps, (5) false positives, (6) planet radius, and (7) period.
\end{itemize}

\subsection {Observing Strategy \& Cadence: Key Factors to Consider} \label{strategypluscadence}
\textbf{Goal}: Detect transits of planets with periods under about 15 days and verify their periods with at least three transits in one 30-night campaign, capturing the full ingress-dip-egress of each transit where the cadence allows.

\textbf{Factors to Consider}
\begin{itemize}
\item\textbf{Transit Duration}: M dwarfs have the shortest transits, e.g. for $R_\star = 0.2\,R_\odot$, $P = 1$ day, about 30 min; K dwarfs typically 1--2 hours; G dwarfs 4--5 hours for short periods. For short-period planets $a$ is small and the duration is short ($\approx \pi a P/R_\star$ scaling).

\item\textbf{Cadence}: We will sample the ingress, dip and egress, with at least 3--5 data points during transit. For 1-hour transits a cadence of 5--10 min is desirable.

\item\textbf{Nightly Observation Time}: The model uses a mean dark night of 7.9 hours, with a 30\,s exposure and about 10\,s of slew and readout per pointing (40\,s), so nine fields can be interleaved at a 6-minute cadence (Section~\ref{cadence-mechanics}).

\item\textbf{Seasonal/Annual Coverage}: The Galactic disk is visible from Chile from September through March, about 7 months of about 30 nights, or 210 nights per season. Weather, technical downtime and moonlight cost about 30--40\% of nights (LSST site statistics; LSST Science Book, \S2.3.5). We assume 65\% usable, which is conservative for the Andean site, or about 137 usable nights per season.

\item\textbf{Field Selection}: Avoid fields with excessive extinction or crowding (see Section~\ref{field-selection-and-footprint}).

\item \textbf{Detection Efficiency}: Detection efficiency is not a single number per stellar class. It depends on planet radius, period, host magnitude and the number of transits in the data, and it is computed from a signal-to-noise gate and a simulated period search in Sections~\ref{survey-yield-derivation} and~\ref{recovery-reliability}. At the faint end (single-visit limit $r\sim$ 24.5) the signal-to-noise ratio is low and most transits detected are around brighter hosts \citep{bianco2022}. Blending, duty cycle and data gaps, and the pipeline's false positives, lower the efficiency further.
\end{itemize}

\subsection{Survey Yield Derivation} \label{survey-yield-derivation}

This subsection gives a calculation that follows each planet from the stellar population to a period-verified detection. The chain is: dwarf-like stars in the 360 fields; planets from published occurrence rates; transit geometry; a signal-to-noise gate; and a simulated period search that returns the share of planets recovered at the correct period, with its false-discovery rate. \textbf{Every number below is conditional on Kepler-derived occurrence rates}: \citet{dressing2015} for M dwarfs (0.5--4\,$R_\oplus$) and \citet{hsu2019} for K and G dwarfs (0.5--16\,$R_\oplus$, applied equally to K and G). They are reference values for a fiducial population, not predictions of what Rubin will find. How occurrence changes with stellar age, metallicity and Galactic environment is largely unmeasured, and measuring it is one of the goals of the survey.

\textbf{Inputs:}
\begin{itemize}
    \item \textbf{Stars:} TRILEGAL stellar populations for the 360 fields, restricted to dwarf-like stars ($\log g \geq 4.0$) with $[\mathrm{Fe/H}] \geq -1$ and $16 \leq r \leq 25.5$, for a total of $4.0\times10^{8}$ stars (M: $2.5\times10^{8}$; K: $1.2\times10^{8}$; G: $3.6\times10^{7}$).
    \item \textbf{Planets:} periods 0.5--30 d, occurrence from the rates above, geometric transit probability $(R_\star+R_p)/a$ computed for each stellar cell (mean 3.3\% for the M-dwarf grid), central-transit duration.
    \item \textbf{Photometry:} the published LSST per-exposure error model \citep{sciencebook2009} with a 24.42\,mag single-visit depth, 30\,s exposures, 6-minute search cadence, and 30 usable nights of 7.9\,h per field and campaign.
    \item \textbf{Gate (``reference set''):} a planet is counted if its expected signal-to-noise ratio is at least 7.1 (a Kepler-style criterion) with at least three exposures in transit, and at least two complete transits can be captured in one campaign.
\end{itemize}

\textbf{Population and reference set.} Table~\ref{tab:yieldchain} gives the counts for all 360 fields. The reference set is the 117,068 transiting planets that pass the gate. It is a reference value for the fiducial population and not a Rubin detection count: whether a planet at the gate is actually found, and found at the correct period, is the subject of the next subsection.

\begin{longtable}[]{@{}lrrrrr@{}}
\caption{Planets in the 360 fields, from the stellar population to the reference set. Rows may not sum exactly because of rounding.} \label{tab:yieldchain} \\
\toprule
\textbf{Host} & \textbf{Dwarf-like stars} & \textbf{Planets/star} & \textbf{Transiting} & \textbf{Reference set} & \textbf{of which $\geq4\,R_\oplus$} \\
\midrule
\endhead
M & $2.5\times10^{8}$ & 1.68 & $1.4\times10^{7}$ & 2,608 & 0 \\
K & $1.2\times10^{8}$ & 0.93 & $4.6\times10^{6}$ & 76,131 & 76,118 \\
G & $3.6\times10^{7}$ & 0.93 & $1.9\times10^{6}$ & 38,328 & 38,328 \\
\midrule
Total & $4.0\times10^{8}$ &  & $2.0\times10^{7}$ & 117,068 & 114,446 \\
\bottomrule
\end{longtable}

The composition of the reference set matters for the science case. \textbf{About 98\% of it is 4\,$R_\oplus$ or larger, and 83\% is 8\,$R_\oplus$ or larger}; only 2,621 planets are smaller than 4\,$R_\oplus$, almost all around M dwarfs. The reason is photometric depth. Of the $2.5\times10^{8}$ M dwarfs, only 0.8 million are brighter than $r=19$ and 7.5 million brighter than $r=21$, and 60\% are fainter than $r=24$. At those magnitudes Earth-size planets (1 of 4.0 million transiting 1--1.5\,$R_\oplus$ planets pass the gate), super-Earths and most sub-Neptunes around M dwarfs are lost, sub-Neptunes pass only to about $r=23$, and giants reach $r=25$. By period, 24\% of the reference set lies below 2 d, 52\% between 2 and 10 d, and 24\% between 10 and 30 d. The M-dwarf part (2,608 planets, all 1--4\,$R_\oplus$) is a sample of mini-Neptunes and sub-Neptunes around the brightest M dwarfs.

\subsection{Recovery and Reliability of the Period Search} \label{recovery-reliability}

Passing the gate does not mean a planet is found at the correct period. As a complement to the simulation of \citet{corley2026}, we injected transits into simulated 30-night Rubin campaigns and searched them with a box-fitting search over 0.5--30 d, requiring at least two events with at least three in-transit points each. The test used 3,400 injected planets drawn from the reference set (50 per cell in a grid of host class, period bin and radius) and 6,000 planet-free light curves, which set the threshold for noise peaks. The noise is Gaussian white noise with the LSST error model; the injected transit is a trapezoid. A planet is \emph{recovered} if the period found is within 1\% of the injected period. A detection is \emph{false} if it is a wrong-period detection of a real planet (half, double, third or triple period, or another peak) or a noise peak in a planet-free light curve.

At a peak signal-to-noise ratio of 8, the period search gives these outcomes for the reference set:
\begin{itemize}
\item 56\% is recovered at the correct period;
\item 10\% is detected at a wrong period (aliases and noise peaks that outweigh the true signal);
\item 33\% is not detected.
\end{itemize}
Reliability depends strongly on the number of complete transits in the data (Table~\ref{tab:reliability}). Two transits cannot fix a period, because any integer divisor fits; half-period aliases are also common because data exist only in the night windows.

\begin{longtable}[]{@{}lrr@{}}
\caption{Completeness and reliability by number of complete transits in the data, at a peak signal-to-noise ratio of 8. Completeness is the share of injected planets recovered at the correct period; reliability is the share of detections at the correct period.} \label{tab:reliability} \\
\toprule
\textbf{Transits} & \textbf{Completeness} & \textbf{Reliability} \\
\midrule
\endhead
2 & 43\% & 61\% \\
3 & 74\% & 88\% \\
4 & 76\% & 88\% \\
5 & 87\% & 92\% \\
6 & 93\% & 97\% \\
$\geq7$ & 87\% & 99.6\% \\
\bottomrule
\end{longtable}

Reliability is already 88\% with three complete transits and passes 95\% only at six or more.

The Kepler-style threshold of 7.1 is too low for this survey. For a search of 55 fields (about $6\times10^{7}$ stars), the unit in which the counts below are first given, a threshold of 7.1 admits about 2,400 empty-field false alarms, whereas a threshold near 8 admits about 9--13 (Gaussian-trials fit to the planet-free peaks; a heavier-tailed fit gives about 2,000, so the threshold needed lies between about 8 and 9--10 even for ideal noise). The number of false alarms scales with the number of stars searched, 3.3 times as many in phase 1 and 6.5 times in the full survey: about 30--45 and 60--85 at a threshold near 8, small against the tens of thousands of planets recovered, so the threshold should need to rise only slightly; it has not been recomputed. We therefore report results at thresholds set by the false-discovery rate rather than at 7.1.

\textbf{Headline quantity.} Table~\ref{tab:operatingpoints} gives the number of planets recovered at the correct period for a stated completeness and false-discovery rate. Completeness is the share of the reference set recovered; the period-recovery false-discovery rate, used throughout this paper, is the share of detections that are false (wrong-period detections plus noise peaks). It does not include astrophysical false positives such as eclipsing binaries and blends. In the standard terms for classifiers \citep{fawcett2006}, completeness is recall, or the true-positive rate; reliability is precision, or the positive predictive value, and equals one minus the false-discovery rate; and the false-alarm probability per star, measured on planet-free light curves, is the false-positive rate, or one minus the specificity. Each row is the combination of threshold and minimum number of recovered events that gives the most planets at or below the stated rate. The injection tests were scaled to a search of 55 fields (15\% of the footprint), where the 5\% row gives $6{,}980\pm300$ planets. Counts scale linearly with the number of fields searched, so the table gives them for the 184 fields of phase 1 and for all 360 fields, in both cases for fields of average yield; fields chosen to span the disk and to take the best fields in each part of it give 16\% more in phase 1 (Section~\ref{staged-design}). Uncertainties are sampling uncertainties from a bootstrap over the injected cases and planet-free light curves, 2--4\% of the count; they do not include the uncertainty in the occurrence rates.

\begin{longtable}[]{@{}rcrrrrr@{}}
\caption{Planets recovered at the correct period, by target false-discovery rate (Gaussian-trials fit to the planet-free peaks), for phase 1 (184 fields) and the full survey (360 fields), at average yield per field. FDR is the period-recovery false-discovery rate. The target FDR is the rate used to set the cuts; the achieved FDR is the rate measured in the injection test. The 5\% row, in bold, is the operating point used for the headline counts.} \label{tab:operatingpoints} \\
\toprule
\textbf{Target FDR} & \textbf{Cuts (S/N, events)} & \textbf{Completeness} & \textbf{Achieved FDR} & \textbf{Phase 1} & \textbf{Full survey} & \textbf{$<4\,R_\oplus$ (phase 1 / full)} \\
\midrule
\endhead
20\% & 7.5, $\geq2$ & 59\% & 19\% & 35,100 & 68,700 & 428 / 838 \\
10\% & 7.5, $\geq3$ & 51\% & 8.6\% & 30,400 & 59,600 & 381 / 746 \\
\textbf{5\%} & \textbf{8.0, $\geq4$} & \textbf{39\%} & \textbf{5.0\%} & \textbf{23,400} & \textbf{45,700} & \textbf{281 / 550} \\
2\% & 7.75, $\geq6$ & 24\% & 1.4\% & 14,600 & 28,500 & 164 / 321 \\
\bottomrule
\end{longtable}

At a false-discovery rate of 5\%, about 23,400 planets are recovered in phase 1 and about 45,700 in the full survey, 39\% of the reference set in the searched fields. This is the operating point used for the headline counts of this paper: a signal-to-noise cut of 8.0 and at least four events. (The 5\% is the false-discovery rate; it is not a recovery rate.) A more conservative (Gumbel) model of the noise tail gives about 5,200 per 55 fields at the same rate, 25\% fewer, or about 34,000 in the full survey. Of the roughly 7,350 detections per 55 fields at the 5\% point, about 360 are wrong-period detections of real planets and about 7 are noise peaks; for the full survey that is about 48,000 detections, of which about 2,400 are wrong-period detections and about 50 are noise peaks.

The requirement on the number of events also acts as a period cut. At a signal-to-noise ratio of 8 and at least four events, completeness is 87\% below 2 d, 44\% between 2 and 6 d, and under 1\% between 6 and 30 d, so a 30-night campaign recovers almost no long-period planets at high reliability. By radius, completeness is 21\% for planets smaller than 4\,$R_\oplus$, 38\% for 4--10\,$R_\oplus$, and 40\% above that. Planets smaller than 4\,$R_\oplus$ are close to the threshold and are the first to be lost: about 280 are recovered at the 5\% rate in phase 1 and about 550 in the full survey.

\begin{figure*}[ht]
\centering
\includegraphics[width=\textwidth]{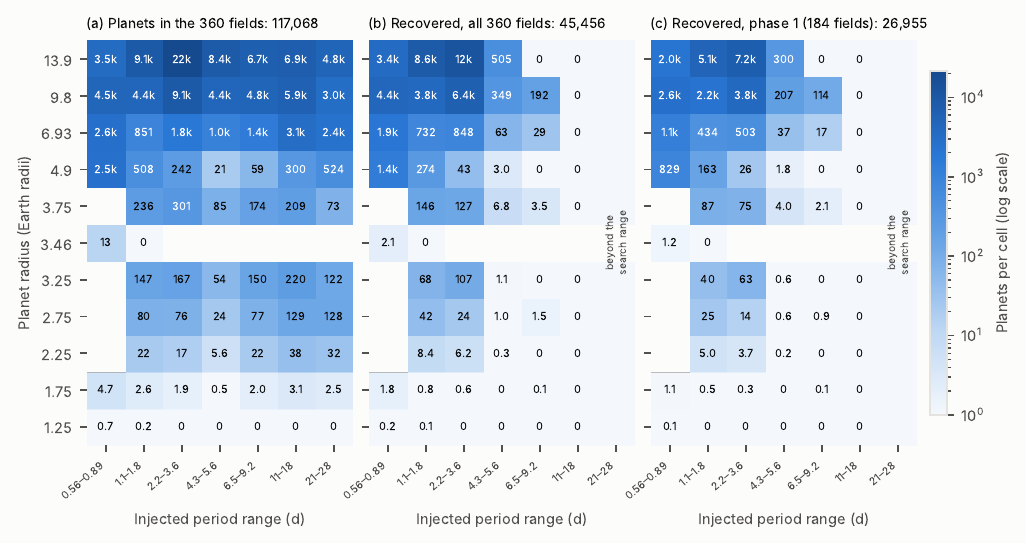}
\caption{Planets per cell of planet radius and injected period. (a) The 117,068 transiting planets in the 360 fields that pass the gate (the reference set of Table~\ref{tab:yieldchain}). (b) Planets recovered at the correct period by the box search at the 5\% operating point of Table~\ref{tab:operatingpoints} (signal-to-noise cut of 8.0, at least four events), for all 360 fields: 45,456, or 39\% of the reference set. (The table gives 45,700 because it scales the count of 6,980 for 55 fields, a number rounded from 55.3.) Of these recovered planets, 7.1\% have hosts brighter than $r=18$ and 20\% brighter than $r=19$; about two thirds of those brighter than $r=18$ are larger than 8\,R$_\oplus$. (c) The same for phase 1, scaling (b) by the 0.59 share of the 360-field yield held by the 184 fields of Table~\ref{tab:fieldsel}: 26,955. Cell values are sums of the yield-model weights of the injected planets (50 per cell), so small cells carry sampling noise; values below 0.05 are shown as 0. The colour scale is logarithmic. The 21--28\,d bin lies beyond the search range.}
\label{fig:recoveredcells}
\end{figure*}

Figure~\ref{fig:recoveredcells} shows where the planets lie in radius and period. At the 5\% operating point, 95\% of the recovered planets are 4.9\,$R_\oplus$ or larger, and 94\% are 6.9\,$R_\oplus$ or larger with periods under 4.5 days, a corner of the plane that holds 53\% of the reference set. No planet with a period above about 10 days is recovered, because four events do not fit in a 30-night campaign. Recovery is the same in every field in the model, so phase 1 shows the same pattern at 0.59 times the counts.

\textbf{Follow-up, validation and confirmation.} These are discovery-stage counts of period-verified candidates, not validated or confirmed planets, and the baseline design spends no time on targeted follow-up. Statistical validation needs a vetting pipeline that gives each candidate a false-positive probability; this is not modelled here. Mass confirmation needs radial velocities. About 7\% of the recovered planets have hosts brighter than $r=18$ and 20\% brighter than $r=19$ (at the 5\% operating point), and about two thirds of the planets around the brighter hosts are 8\,$R_\oplus$ or larger. These are within reach of radial-velocity follow-up with the largest telescopes, with the ELT expected in 2030 and its ANDES spectrograph in the mid-2030s, so that a target list from the early campaigns would be ready when it arrives; the faint majority can be statistically validated but not confirmed, and how to confirm it is an open problem. Both steps are left to follow-up work. For comparison, a design that spends 70\% of the pointings on a targeted third transit of every candidate confirms about 8,250 planets in 55 fields in the allocation model (about 8,100 with simulated recovery, and about 7,200 if false and wrong-period candidates each cost as much follow-up as a real one); Section~\ref{staged-design} gives the cost of any such share.

\textbf{Limitations.} The simulation uses Gaussian white noise and a trapezoidal transit. A limb-darkened transit does not lower the recovery (it is slightly higher, but the sample is smaller). Per-night red noise of 0.1\% without detrending would raise the threshold needed for the same false-alarm level to a signal-to-noise ratio of about 10--12 and lower the count recovered at 5\% to about 6,200 per 55 fields, 11\% fewer; this is indicative only (Figure~\ref{fig:example} and Appendix~\ref{app:examples} illustrate the effect of such noise and of a per-night median detrending on single cases). The test does not include stellar variability, crowding, flares or data outliers, or astrophysical false positives such as eclipsing binaries and blends, so the counts above should be read as upper bounds. The counts scale linearly with the number of fields and assume the same completeness in every field; crowding, which is worst in the densest fields, is not modelled. Only the strongest peak in each light curve is scored; a pipeline that follows several peaks would recover some planets that this test counts as wrong-period.

\subsubsection{Comparison with Other Period-Search Algorithms} \label{search-comparison}

The searches above use a box-fitting algorithm \citep{kovacs2002}. Two other searches could improve on it by the time of the survey: Transit Least Squares (TLS; \citealt{hippke2019}), which fits a limb-darkened transit shape, and CETRA \citep{smith2025}, a search implemented for graphics processing units (GPUs) that scans a transit model over a grid of mid-times and durations and folds the result over trial periods. In the benchmark of its authors, 20,000 synthetic space-based light curves, CETRA recovered up to 5\% more periods than TLS at low and moderate noise and 21\% more at the highest noise level; they did not assess false positives. Those light curves are long and continuous. Ours are short and gapped (30 nights of 7.9 hours), so we tested the three searches on the same simulated survey data. Here a \emph{false alarm} is a statistical one, a period found in a light curve that contains no planet; eclipsing binaries and blends are not modelled.

\textbf{Design.} The test was specified, and its settings and analysis code frozen with checksums, before it was run (24 November 2026). All three searches ran on the same light curves: a 6-minute cadence, 30 nights, white noise, 3,400 injected planets (50 in each of 68 cells of host class, period bin and radius, weighted by the yield model) and 6,000 planet-free light curves, with one fixed random seed that had not been used in earlier tests. A planet counts as \emph{recovered} if the period found is within 1\% of the injected period. Recovery at the correct period is the product this paper counts (Section~\ref{period-verification}); it is neither statistical validation nor confirmation. We report differences between two percentages in percentage points (``points''). The three searches use the same period range (0.5 to 14.65 d, because TLS stops at half the 29.3-d baseline) and the same duration window: the shortest and longest durations are fractions of the period derived from the star's radius and mass, each allowed to vary by 30\% (about 0.8\% to 12\% of the period for a Sun-like star). Planets with a true period above 14.65 d are left out of the comparison (2,698 of the 3,400 remain). TLS derives this window itself; the box search and CETRA were given the same numbers. CETRA was also given the shape of the injected transit, with the limb-darkening law that TLS uses, in place of its built-in model, and its own period grid. Each search's detection threshold was set from its own planet-free peaks, by a Gaussian-trials fit to their tail, at a false-alarm probability per star of $10^{-2}$, $10^{-4}$ and $10^{-6}$. With 6,000 planet-free curves the lowest level measured directly is about $1.7\times10^{-4}$, so $10^{-4}$ and $10^{-6}$ rest on the fit; at $10^{-3}$ the fitted and empirical thresholds agree (CETRA 6.55 and 6.53, in units of signal-to-noise ratio) and so do the recoveries. TLS is scored with its signal-to-noise ratio (SNR) and, for reference, its signal detection efficiency (SDE).

\textbf{Rule and sets.} The rule fixed in advance: CETRA must recover at least 5 points more planets than the better of the box search and TLS (SNR) at a false-alarm probability of $10^{-4}$, with a 95\% bootstrap interval of the difference that excludes zero. If the upper 95\% limit is below 5 points, a 5-point advantage is excluded; otherwise the result is inconclusive. The bootstrap uses 2,000 replicates; it resamples the injected planets within cells and the planet-free curves, jointly for the three searches, and refits the tails. The primary set uses limb-darkened transits with the planet crossing the star's centre ($b=0$). Two further sets, reported but not used for the verdict, use the same planets and noise with impact parameters $b$ drawn uniformly from 0 to 0.9, and trapezoid transits at $b=0$ for continuity with earlier tests. Among the 2,698 transits compared, 4 are longer than the window's maximum at $b=0$, and when $b$ reaches 0.9 a further 20 are shorter than its minimum.

{\small\setlength{\tabcolsep}{4pt}
\begin{longtable}[]{@{}llrrrrl@{}}
\caption{Share of injected planets (\%) recovered at the correct period at a false-alarm probability per star $P_{\rm FA}$, for the three searches, with the same duration window and period range (0.5 to 14.65 d). The last column is CETRA minus the better of the box search and TLS (SNR), in percentage points, with the 95\% bootstrap interval; it can differ by 0.1 from the difference of the rounded columns. The pre-registered target is $+5$ at $P_{\rm FA}=10^{-4}$.} \label{tab:searchcomparison} \\
\toprule
\textbf{Set} & $P_{\rm FA}$ & \textbf{CETRA} & \textbf{Box} & \textbf{TLS SNR} & \textbf{TLS SDE} & \textbf{CETRA $-$ best} \\
\midrule
\endhead
Primary: limb-dark., $b=0$ & $10^{-2}$ & 72.7 & 73.7 & 72.6 & 61.6 & $-1.0$ ($-3.6$, $+1.1$) \\
 & $10^{-4}$ & 71.3 & 72.0 & 72.0 & 51.1 & $-0.7$ ($-4.1$, $+0.9$) \\
 & $10^{-6}$ & 69.0 & 70.1 & 68.5 & 40.2 & $-1.1$ ($-3.8$, $+1.0$) \\
\midrule
Limb-dark., $b=0$--0.9 & $10^{-2}$ & 68.7 & 69.9 & 67.4 & 57.3 & $-1.2$ ($-3.5$, $+1.0$) \\
 & $10^{-4}$ & 66.7 & 67.4 & 63.8 & 47.3 & $-0.7$ ($-3.0$, $+1.5$) \\
 & $10^{-6}$ & 62.9 & 64.6 & 61.0 & 36.5 & $-1.7$ ($-4.5$, $+0.8$) \\
\midrule
Trapezoid, $b=0$ & $10^{-2}$ & 72.6 & 72.1 & 72.4 & 59.6 & $+0.1$ ($-2.3$, $+1.7$) \\
 & $10^{-4}$ & 69.9 & 69.6 & 69.4 & 47.3 & $+0.3$ ($-2.3$, $+1.8$) \\
 & $10^{-6}$ & 67.1 & 66.5 & 65.7 & 36.9 & $+0.5$ ($-2.8$, $+2.1$) \\
\bottomrule
\end{longtable}}

\begin{figure}[ht]
\centering
\includegraphics[width=\textwidth]{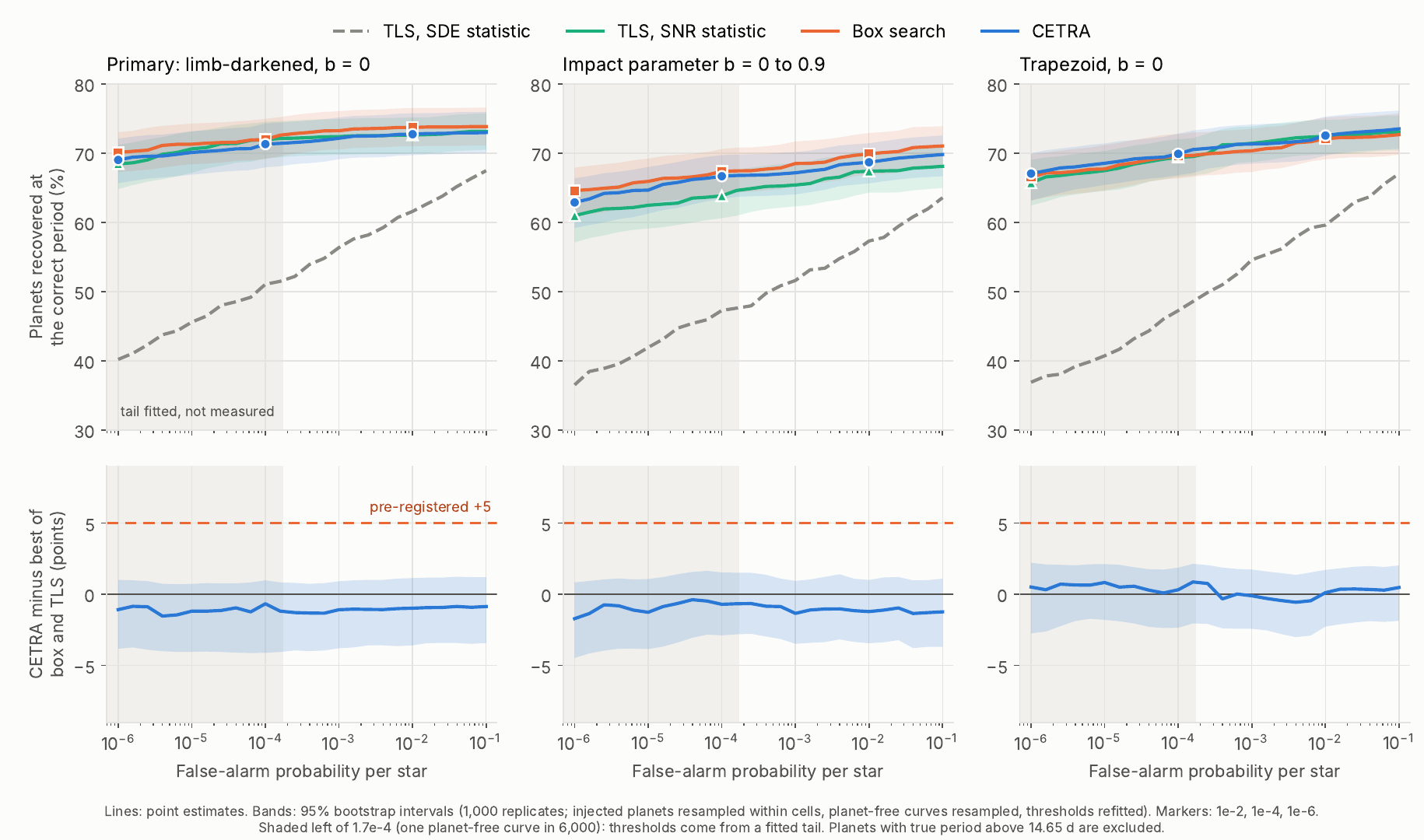}
\caption{Receiver operating characteristic curves \citep{fawcett2006} for the period search in the three sets of Table~\ref{tab:searchcomparison}. Top: share of injected planets recovered at the correct period against false-alarm probability per star, for CETRA, the box search and TLS (SNR and SDE statistics). Bottom: CETRA minus the better of the box search and TLS (SNR), with the pre-registered target of $+5$ percentage points. Bands are 95\% bootstrap intervals. Markers show the three levels of the table; left of $1.7\times10^{-4}$ the thresholds come from a fitted tail and not from a direct count of planet-free peaks.}
\label{fig:searchroc}
\end{figure}

\textbf{Result.} CETRA does not meet the rule, and a 5-point advantage is excluded (Table~\ref{tab:searchcomparison}, Figure~\ref{fig:searchroc}). In the primary set at $10^{-4}$ CETRA recovers 71.3\% of the planets against 72.0\% for the box search and for TLS, a difference of $-0.7$ points with a 95\% interval of $-4.1$ to $+0.9$. The impact-parameter and trapezoid sets give the same verdict ($-0.7$ with an interval of $-3.0$ to $+1.5$, and $+0.3$ with $-2.3$ to $+1.8$), as do the levels $10^{-2}$ and $10^{-6}$. In the primary set the three searches are level to within about 1.5 points, and the intervals, about $\pm2.5$ points, rule out a lead of 5. The choice of period search therefore matters little for the recovery counts. The area under each recovery curve between $10^{-6}$ and $10^{-2}$ on the logarithmic axis, which we computed after the verdict as an exploratory summary, gives the same picture: 71.1\% for CETRA against 72.2\% (box) and 71.4\% (TLS) in the primary set. TLS with its SDE statistic recovers 10 to 29 points fewer planets than with its SNR statistic at these false-alarm levels. When transits are not central ($b$ up to 0.9) all searches recover fewer planets: the box search and CETRA lose 4.6 points at $10^{-4}$ and TLS 8.1, probably because its template is a central transit, although we did not test this. CETRA does flag more injected planets than the box search at any period (88.9\% against 83.0\% at $10^{-4}$, primary set), but the extra detections are mostly at an alias period, which on gapped data fits the same in-transit points as the true one: counting aliases as correct, its lead falls from 5.9 points to 1.2 (interval $-1.4$ to $+2.2$). In the confusion matrix at $10^{-4}$, 2 of the 6,000 planet-free curves exceed CETRA's threshold and none exceed the box search's or TLS's, against an expected 0.6. Illustratively, for the primary set, if 1 in 100 stars hosted a recoverable planet the false-alarm probability that maximises the F1 score would be $6\times10^{-5}$ to $1.6\times10^{-4}$ depending on the search, and $4\times10^{-6}$ to $10^{-5}$ if 1 in 1,000 did; these planet fractions are not survey predictions.

\textbf{Replication.} One of us (A.~Kova\v{c}evi\'c) repeated the larger test independently on a second platform (an NVIDIA A100 GPU with 40\,GB in Kragujevac, Serbia), with the frozen settings and analysis code; the checksums were verified before the runs and before the analysis, and the injected planets are identical. The verdict is the same: a 5-point advantage is excluded in all three sets at all three false-alarm levels (Table~\ref{tab:replication}). TLS gives the same outcome for every planet in all three sets. CETRA differs for one planet in the primary set and two in the trapezoid set, in each case where two alias peaks have exactly the same signal-to-noise ratio and the platforms pick different ones. Only one of these changes a count: in the trapezoid set a planet carrying 0.4\% of the weight is recovered at the true period on one platform and at twice it on the other, which moves CETRA at $10^{-2}$ from 72.6\% to 73.0\%. The same planet also moves it at $10^{-3}$ (71.3\% to 71.8\%), because its signal-to-noise ratio of 6.62 lies between the thresholds for $10^{-3}$ (6.55) and $10^{-4}$ (6.96); at $10^{-4}$ and $10^{-6}$ the two platforms agree exactly. The box search picks a different period for 46, 37 and 38 of the 3,400 injected planets in the three sets (in the primary set, 22 recovered only on Sol and 13 only at Kragujevac, so its value at $10^{-4}$ is 72.0\% on one platform and 71.2\% on the other). Within the compared range the signal-to-noise ratio of the box search's peak is identical in every one of these planets, so it too is choosing between exactly tied alias periods, as in the earlier test. No verdict changes.

{\small\setlength{\tabcolsep}{4pt}
\begin{longtable}[]{@{}llrrrl@{}}
\caption{The larger test on two platforms: share of injected planets (\%) recovered at the correct period at $P_{\rm FA}=10^{-4}$, and CETRA minus the better of the box search and TLS (SNR) in percentage points with the 95\% bootstrap interval. Sol is the Arizona State University supercomputer; Kragujevac is the National AI Platform of the Republic of Serbia, at the State Data Center in Kragujevac (NVIDIA DGX A100 nodes). Both platforms used NVIDIA A100 GPUs (80\,GB on Sol, 40\,GB at Kragujevac). The two platforms used the same injected planets, settings and analysis code.} \label{tab:replication} \\
\toprule
\textbf{Set} & \textbf{Platform} & \textbf{CETRA} & \textbf{Box} & \textbf{TLS SNR} & \textbf{CETRA $-$ best} \\
\midrule
\endhead
Primary: limb-dark., $b=0$ & Sol & 71.3 & 72.0 & 72.0 & $-0.7$ ($-4.1$, $+0.9$) \\
 & Kragujevac & 71.3 & 71.2 & 72.0 & $-0.6$ ($-3.9$, $+1.4$) \\
\midrule
Limb-dark., $b=0$--0.9 & Sol & 66.7 & 67.4 & 63.8 & $-0.7$ ($-3.0$, $+1.5$) \\
 & Kragujevac & 66.7 & 67.4 & 63.8 & $-0.8$ ($-3.0$, $+1.5$) \\
\midrule
Trapezoid, $b=0$ & Sol & 69.9 & 69.6 & 69.4 & $+0.3$ ($-2.3$, $+1.8$) \\
 & Kragujevac & 69.9 & 70.1 & 69.4 & $-0.2$ ($-2.7$, $+1.5$) \\
\bottomrule
\end{longtable}}

\textbf{Single transits and combinations.} The recovery counts hide a difference between the searches. In the primary set, 10.9\% of the compared planets (by weight) show only one transit with at least three in-transit points in the 30 nights, and 4.8\% show none, so no search can recover their period. At $10^{-4}$ CETRA flags 66\% of the single-transit planets, the box search 18\% and TLS 6\%, but almost never at the correct period (1\% or less), so these are not recoveries in our sense. For planets with two or more such transits (84.3\% of the weight) the three searches recover 84.4\% (CETRA), 85.2\% (box) and 85.3\% (TLS). By number of transits the order changes: with three transits TLS leads (90.5\% against 82.3\% for CETRA and 72.7\% for the box search), whereas with two, and with four or more, the three searches are within 4 points of each other. A single transit gives no period, so these detections are not period-verified candidates in our sense; they could matter for a search for single events or long-period planets, which this paper does not address. Of the 249 planets (counted without weights) that CETRA detects at an unrelated period, 143 have at most one transit; most of the other 106 are at 3/2, 2/3 or 3/4 of the true period. A combination of searches could recover more: counting a planet as recovered if any of the three searches finds it at the correct period gives 79.2\% (CETRA with TLS alone, 77.0\%), against 72.0\% for the best single search. These are upper bounds, because each added search adds false alarms; the false-alarm rate of a combination has to be measured before it can be compared at matched false alarms.

\textbf{Where the searches succeed and fail.} The percentages above are weighted by the yield model, and 98\% of that weight lies in planets of 4.9 Earth radii or larger (54\% in the largest class, 13.9 Earth radii; Figure~\ref{fig:inputs}). We therefore also looked at the recovery of the injected planets without weights, each counted once, as an exploratory analysis after the verdict (Figures~\ref{fig:heatcomp}--\ref{fig:recoveryparams}; the cell values and their 90\% intervals are in the supplementary files). At $10^{-4}$ the three searches recover 61.6\% (CETRA), 61.5\% (box) and 60.3\% (TLS) of the planets in this way. Planets smaller than 4 Earth radii are recovered 58.0\%, 57.1\% and 56.7\% of the time, and planets of 4.8 Earth radii or larger 66.6\%, 67.6\% and 65.4\%. Period matters more than size or host star (Figure~\ref{fig:recoveryparams}). Recovery falls from about 85--93\% below 2 days to 17--32\% at 6.5--9.2 days and to 1--7\% at 11--18 days, where fewer than three transits fall in the 29.3-day baseline. The searches do not rank the same at all periods. TLS recovers more planets at short periods (92.7\% at 1.1--1.8 days against 88.7\% for CETRA and 89.6\% for the box search, and 83.6\% against 79.0\% and 77.2\% at 2.2--3.6 days) and clearly fewer at 6.5--9.2 days (17.2\% against 30.6\% and 32.4\%) and at 11--18 days (1.0\% against 7.0\% and 6.4\%). This is consistent with the equal totals above, and with the possibility that a combination of searches would do better than any one of them. Of the planets each search detects above its threshold at $10^{-4}$, 81.3\% (CETRA), 83.1\% (box) and 85.5\% (TLS) are at the correct period (Figure~\ref{fig:heatppv}); this positive predictive value counts a detection at the wrong period as a false positive and leaves out the planet-free false alarms reported above. It falls with period for all three, from 96--99\% below 2 days to 43--61\% at 6.5--9.2 days, and is lowest for TLS at long periods. Figure~\ref{fig:periodio} shows where the wrong periods lie. About 130 detections in each search sit at one third, one half, twice or three times the true period, and the remaining wrong periods number 249 for CETRA, 202 for the box search and 147 for TLS, of which 143, 90 and 33 are planets with at most one observed transit.

\begin{figure*}[ht]
\centering
\includegraphics[width=\textwidth]{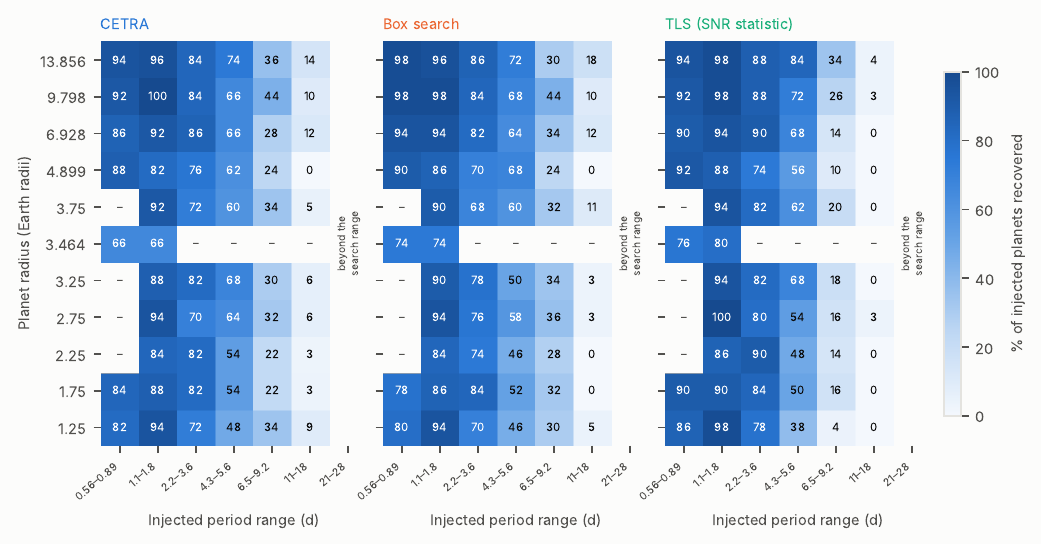}
\caption{Completeness: share of injected planets recovered at the correct period at $P_{\rm FA}=10^{-4}$, for planet radius against injected period (primary set, limb-darkened transits, $b=0$, Sol run). Each cell holds 50 injected planets (20 to 38 in the 11--18 d bin, which is cut at the search limit of 14.65 d); planets are counted once, without weights. A dash marks a combination that was not injected, and the 21--28 d bin lies beyond the search range. The 3.46 Earth-radius class was injected only at the shortest periods. The 90\% binomial interval of every cell is in the supplementary table.}
\label{fig:heatcomp}
\end{figure*}

\begin{figure*}[ht]
\centering
\includegraphics[width=\textwidth]{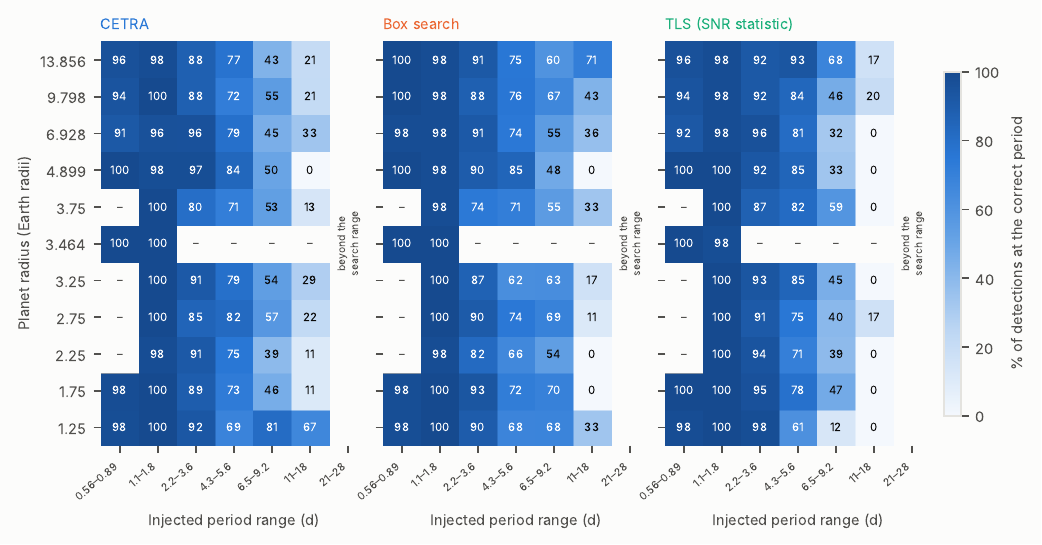}
\caption{Reliability: share of detections above the $10^{-4}$ threshold that are at the correct period (positive predictive value), for the cells of Figure~\ref{fig:heatcomp}. A detection at the wrong period counts as a false positive; false alarms in planet-free light curves are not included. ``None detected'' marks cells in which the search detected no planet above its threshold.}
\label{fig:heatppv}
\end{figure*}

\begin{figure*}[ht]
\centering
\includegraphics[width=\textwidth]{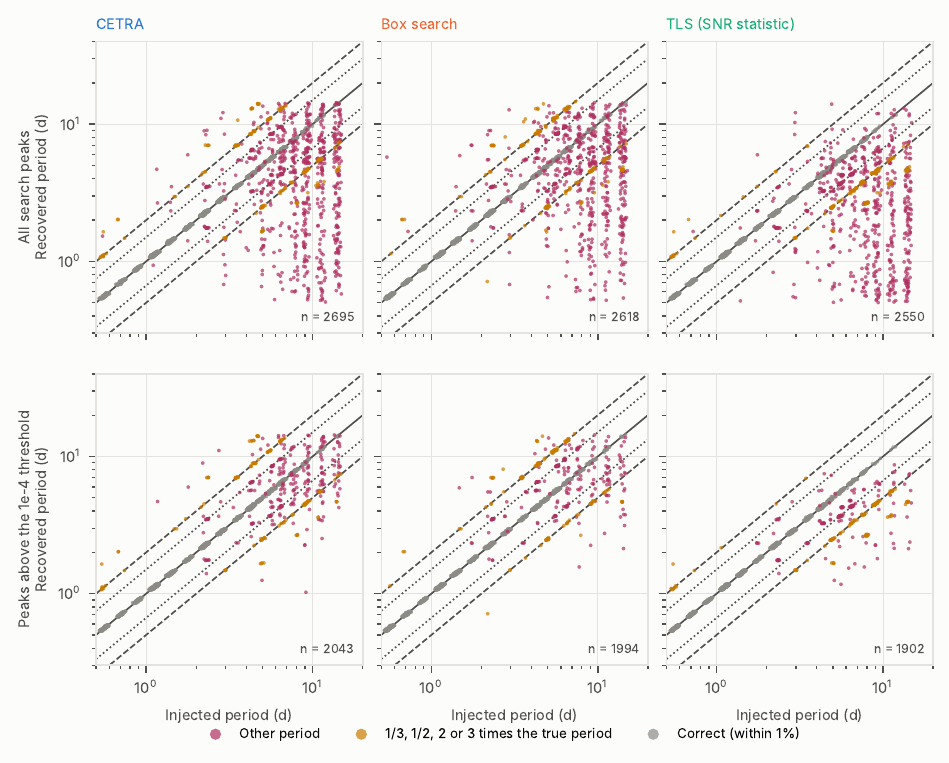}
\caption{Recovered against injected period for the primary set ($P<14.65$ d). Top: the strongest peak of each search for every planet. Bottom: only peaks above the threshold at $P_{\rm FA}=10^{-4}$. Solid line: the true period; dashed: twice and half the true period; dotted: 3/2 and 2/3 of it. Grey points are within 1\% of the true period, orange points at one third, one half, twice or three times it, and magenta points elsewhere. Points are scattered by 1.2\% in injected period for visibility.}
\label{fig:periodio}
\end{figure*}

\begin{figure*}[ht]
\centering
\includegraphics[width=\textwidth]{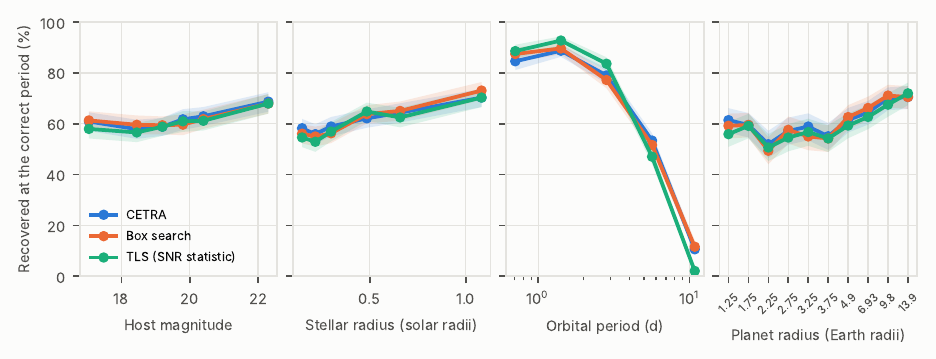}
\caption{Share of injected planets recovered at the correct period at $P_{\rm FA}=10^{-4}$ against host magnitude, stellar radius, injected period and planet radius (primary set, $P<14.65$ d, without weights). Bands are 90\% binomial intervals. Magnitude and stellar radius are in six bins of equal counts and period in five bins. Each point is a marginal over the other parameters, which are not independent in the design. The 3.46 Earth-radius class, injected only at $P<1.8$ d, is left out of the radius panel.}
\label{fig:recoveryparams}
\end{figure*}

\begin{figure*}[ht]
\centering
\includegraphics[width=0.92\textwidth]{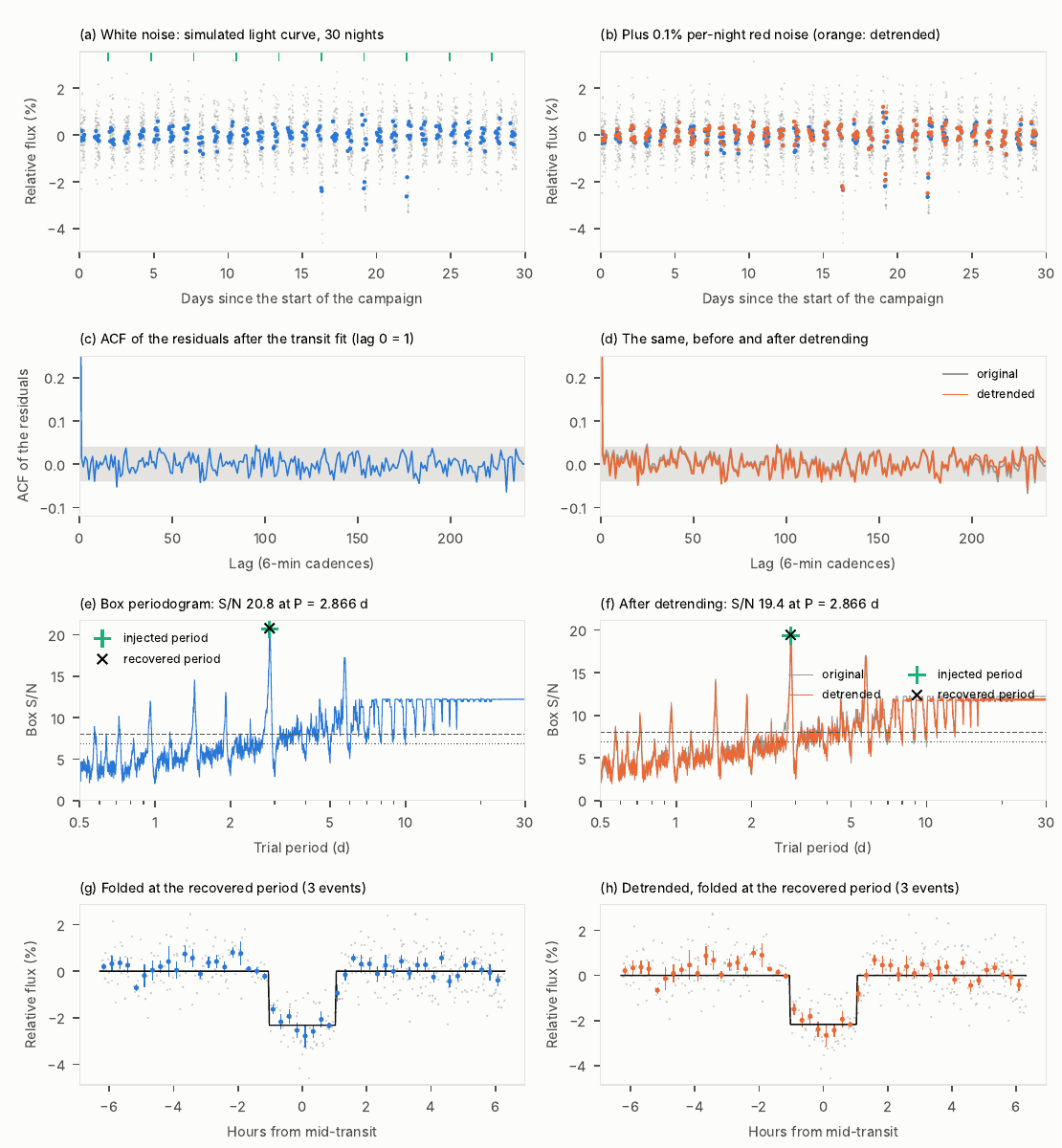}
\caption{One simulated planet through the box search (a 13.9\,$R_\oplus$ planet at $P=2.870$ d, host $r=20.6$, transit duration 143 min, depth 2.1\%; a single noise realisation, not a stored case of the test). Left: the white-noise model of the baseline. Right: the same planet with 0.1\% per-night red noise (blue, original; orange, after subtracting each night's median flux, an illustrative detrending). (a, b) The 30 nights: grey points are single 6-minute exposures, coloured points are 1-hour bins, green ticks are the predicted transit times (those that fall in the nightly windows are seen). (c, d) Autocorrelation function of the residuals after the best box fit, with the 95\% bands expected for white noise; lag 0 is 1 and is cut off. (e, f) Box periodogram, the signal-to-noise ratio of the best box at each trial period. Dashed and dotted lines are the signal-to-noise cuts of 8.0 and 6.84, the green plus is the injected period and the black cross the recovered one; the flat level above about 10 d comes from a single event, which does not meet the two-event requirement. (g, h) Light curve folded at the recovered period, with the box model; points are 6-minute exposures and 15-minute bins.}
\label{fig:example}
\end{figure*}

\begin{figure*}[ht]
\centering
\includegraphics[width=\textwidth]{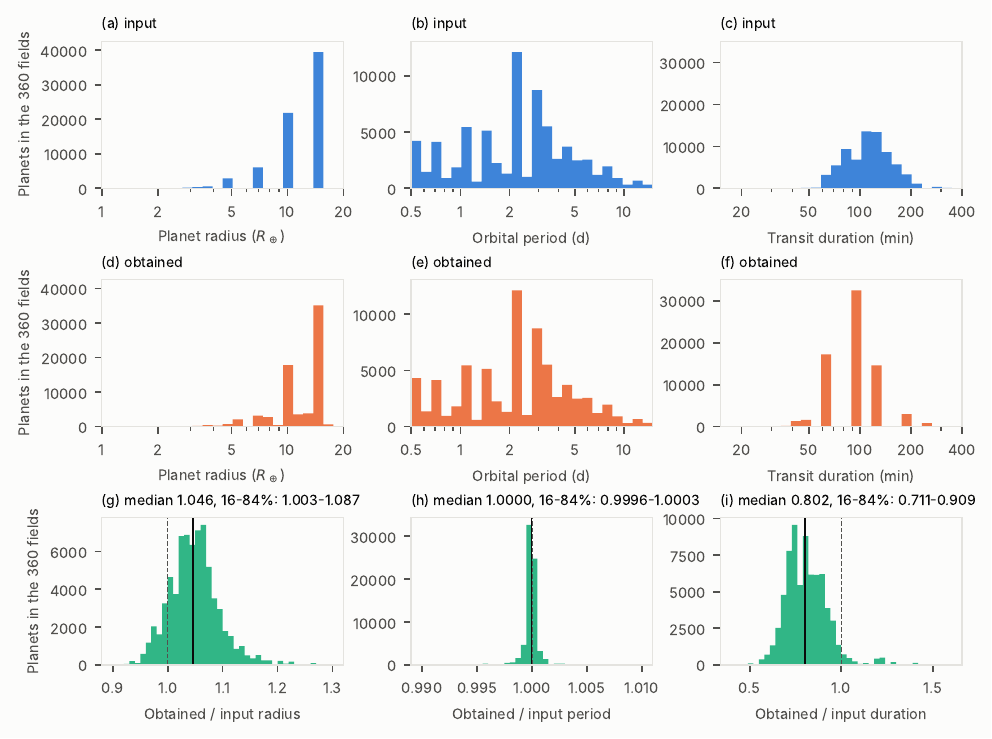}
\caption{Input and obtained parameters of the planets recovered at the correct period in the primary set (1,658 injected planets, 71,374 when weighted by the yield model to the 360 fields; box search, signal-to-noise cut of 6.84, $P<14.65$ d, limb-darkened transits). Top: the injected radius, period and transit duration of all planets in the primary set, weighted by the yield model. Middle: the same parameters as obtained by the search, for the recovered planets. The radius is the injected radius scaled by the square root of the ratio of fitted to injected depth; the period is that of the box search; the duration is the box width (nine values from 27 to 360 minutes, so the histogram is discrete). Bottom: obtained over input value for the recovered planets, with the median (solid line) and the 16--84\% range in the panel title; the dashed line marks equality.}
\label{fig:inout}
\end{figure*}

\textbf{An example, and input against obtained parameters.} Figure~\ref{fig:example} follows one simulated planet through the search: a 13.9\,$R_\oplus$ planet at $P=2.870$ d around a faint G dwarf ($r=20.6$), with a transit 143 minutes long and 2.1\% deep. The left column is the white-noise model of the baseline, which has no detrending; the right column adds the 0.1\% per-night red noise of the test described below and subtracts each night's median flux. The box search recovers the period (2.866 d, from three events) at a signal-to-noise ratio of 20.8 in white noise and 19.4 after detrending. This is an illustration built from one noise realisation, and the simple per-night median stands in for a detrending step that the survey has not yet specified; no headline count in this paper uses it. The autocorrelation function of the residuals is flat before and after detrending, because for a host this faint the 0.1\% nightly offsets are small beside the white noise of a single exposure (0.85\%); Appendix~\ref{app:examples} shows brighter hosts, binned to 30 minutes, for which the nightly offsets appear in the autocorrelation and the detrending removes them (Figure~\ref{fig:detrendex}), and examples of successful and failed periodograms (Figure~\ref{fig:pgex}). Figure~\ref{fig:inout} compares the input and obtained parameters of the planets recovered at the correct period in the primary set. The period is recovered to a few parts in $10^{4}$ (16--84\% range of the ratio 0.9996--1.0003). The obtained radius, from the fitted depth, is a median of 4.6\% above the input (ratio 1.003--1.087 at 16--84\%); part of this excess is expected from selection, since near the threshold a planet is more likely to be recovered when noise deepens the fit, and we have not separated other contributions. The obtained duration is the width of the best box, taken from a grid of nine widths from 27 to 360 minutes, so the durations are discrete; the median is 0.80 of the injected duration, because a box fitted to a limb-darkened transit favours a width shorter than the full transit. These are the parameters the search returns, not a model fit; a transit model fitted to each candidate would give better radii and durations.

\textbf{Cost.} CETRA took a median of about 2 s per light curve on one NVIDIA A100 GPU, against 0.37 s for the box search and 0.9 s for TLS on one CPU core. The 16,200 CETRA light curves of this test (three injected sets and the shared planet-free set) cost about 10 GPU-hours.

\textbf{Earlier, smaller tests.} A first test with 1,020 injected planets and 1,500 planet-free curves, run before this one, covered red noise as well and also found no 5-point lead for CETRA; there CETRA was not given a duration window or the injected transit shape. Its red noise was a random flux offset for each night, drawn independently from a Gaussian of 0.1\% rms (not a $1/f$ spectrum), and CETRA's rejection of negative fluxes, which occurs for the faintest stars, was handled by rescaling the deviations and errors by a common factor, which leaves the signal-to-noise ratio unchanged. With red noise and no detrending CETRA led by 1.2 to 3.2 points; after subtracting each night's median flux the box search led by 1.2 to 1.7 points, because the detrend removes about 8\% of the transit signal-to-noise ratio for both searches but lowers the box search's false-alarm threshold more. The choice of detrending moved recovery by as much as the choice of search, and a similar dependence on the filter was reported for simulated PLATO data \citep{talens2026}. In that test TLS trailed the better of the other two by 3 to 5 points in white noise; with the same window and period range in the larger test TLS is level with the box search, and we have not isolated the cause. A cascade, in which the box search runs on every star and CETRA only on the 1\% or 10\% of stars whose box peak passes a loose cut, kept recovery within 0.5 points of CETRA alone at 1\% to 10\% of its cost (for cuts passing 1\% or 10\% of planet-free stars); it added no recovery. The first test was repeated independently by one of us (A.~Kova\v{c}evi\'c) on a second platform, where the CETRA and TLS results reproduced exactly and the box search differed only where alias periods are exactly tied. Red-noise cases were not rerun at the larger size.

\textbf{Limits and next steps.} The comparison covers statistical false alarms in planet-free light curves only. Astrophysical false positives, such as eclipsing binaries and blends, are not modelled, and neither are stellar variability or flares. The duration window assumes circular orbits; it allows shorter durations for off-centre transits (20 of the 2,698 compared transits at $b$ up to 0.9 still fall below it) but eccentric orbits, which can lengthen the transit, were not tested, and the ingress length of the injected transits varies with each planet's size whereas the CETRA and TLS templates are fixed. The three searches also use different period and duration grids, and the box search and CETRA stop at 6-hour durations whereas TLS does not (1 of the 2,698 compared transits is longer). CETRA's settings were fixed in advance and not tuned. Recovery in this survey appears to be limited by noise, daily gaps and period aliasing and not by the choice of search. We therefore keep the box search as the baseline, with a per-night detrend if red noise is present, and treat TLS or CETRA as optional second stages on the surviving candidates.

\subsection{The Staged Design: Capacity, Phases and Choice of Fields} \label{staged-design}

\textbf{Capacity.} One 30-night campaign on one field requires 2,377 pointings, because nine fields share each 6-minute cycle. A season at 90\% of the telescope time is 87,600 pointings, so one season searches 36.9 fields, five seasons (438,000 pointings) search 184 fields (51\% of the footprint), and all 360 fields take 9.8 seasons. We therefore propose two phases (Table~\ref{tab:staged}). Phase 1, five seasons, searches 184 fields. Phase 2, a further 4.8 seasons, searches the remaining 176. Every field is observed in one campaign, and every planet is counted from the data of its own campaign, with no time spent on targeted follow-up. Phase 1 stands on its own as a census of half of the footprint, and phase 2 is a decision for after it (Section~\ref{schedule-extension}). The counts scale linearly with the number of fields; the choice of fields moves them (below).

\begin{longtable}[]{@{}lccrrr@{}}
\caption{The staged design in the baseline model (6-minute cadence, 30-night campaigns, 90\% of the observing time, no targeted follow-up). Recovered planets are at a 5\% false-discovery rate, scaled from 6,980 per 55 fields (Table~\ref{tab:operatingpoints}). ``Average'' takes fields of average yield; ``spread'' takes the 184 fields of Table~\ref{tab:fieldsel} in phase 1 and the rest in phase 2. The last column is the allocation-model count of planets seen in three or more complete transits within their campaign, for average fields.} \label{tab:staged} \\
\toprule
 & \textbf{Seasons} & \textbf{Fields searched} & \textbf{Recovered, average} & \textbf{Recovered, spread} & \textbf{Allocation model} \\
\midrule
\endhead
Phase 1 & 1--5 & 184 & 23,400 & 27,100 & 24,100 \\
Phase 2 & 6--10 (4.8) & 176 & 22,300 & 18,600 & 23,000 \\
\midrule
Full survey & 9.8 & 360 & 45,700 & 45,700 & 47,100 \\
\bottomrule
\end{longtable}

The recovery-based counts and the allocation model agree within 4\% (23,400 and 24,100 in phase 1; 45,700 and 47,100 in the full survey), although they are built differently: one scales an injection and recovery test, the other counts planets that show three or more complete transits in their campaign.

\textbf{Targeted follow-up is an option, not part of the baseline.} Table~\ref{tab:followup} shows what reserving a share of the pointings for targeted visits costs in fields and planets. A targeted visit adds a complete transit to a candidate that has fewer than three in its campaign. In the allocation model every 10\% of the pointings given to such visits costs about 5\% of the planets (22,900 against 24,100 at 10\%). A design that gives them 70\% searches only 55 fields and counts 9,600 planets; if every candidate must instead receive its own targeted third transit, the count at the 70\% split is 8,255. Neither the validation nor the confirmation of Section~\ref{recovery-reliability} is bought by these visits: they add a third transit, not a mass or a false-positive probability.

\begin{longtable}[]{@{}rrr@{}}
\caption{Share of the pointings spent on targeted follow-up against the fields searched in five seasons and the planets counted (planets seen in three or more complete transits in their campaign, or made so by a targeted visit; allocation model, 90\% of the observing time).} \label{tab:followup} \\
\toprule
\textbf{Follow-up share} & \textbf{Fields searched} & \textbf{Planets} \\
\midrule
\endhead
0\% (baseline) & 184 & 24,100 \\
10\% & 166 & 22,900 \\
20\% & 147 & 21,600 \\
30\% & 129 & 20,100 \\
50\% & 92 & 16,000 \\
70\% & 55 & 9,600 \\
\bottomrule
\end{longtable}

\textbf{Campaign length and cadence.} A shorter campaign or a coarser cadence reaches all 360 fields sooner (Table~\ref{tab:fullgrid}). A 15-night campaign reaches all 360 fields in 4.9 seasons, but a planet needs three transits in 15 nights, so periods above about 5 days are lost first and the count is 21,600. A 12-minute cadence reaches all 360 fields in 4.9 seasons with 38,300 planets, but at the cost of the M-dwarf sample and of signal per transit (Section~\ref{core-strategy}). Recovery was tested only at 6 minutes and 30 nights, so the other rows are upper bounds.

\begin{longtable}[]{@{}rrrrr@{}}
\caption{Cadence and campaign length against the time to search all 360 fields (allocation model, 90\% of the observing time, one campaign per field, no targeted follow-up). Planets are those seen in three or more complete transits within their campaign; they are ceilings, because recovery was tested only at 6 minutes and 30 nights.} \label{tab:fullgrid} \\
\toprule
\textbf{Cadence (min)} & \textbf{Campaign (nights)} & \textbf{Seasons for all 360 fields} & \textbf{Planets, all 360 fields} & \textbf{Planets in five seasons} \\
\midrule
\endhead
6 & 30 & 9.8 & 47,100 & 24,100 \\
6 & 20 & 6.5 & 30,700 & 23,500 \\
6 & 15 & 4.9 & 21,600 & 21,600 \\
9 & 30 & 6.8 & 41,800 & 30,900 \\
12 & 30 & 4.9 & 38,300 & 38,300 \\
12 & 20 & 3.3 & 24,500 & 24,500 \\
\bottomrule
\end{longtable}

\textbf{Which fields.} Which 184 fields come first matters more than the number. The yield of a field in the model, the planets discoverable in one campaign given its star counts, varies by a factor of 34 from field to field. We compared four selections of 184 fields (Table~\ref{tab:fieldsel}): fields drawn at random, the densest fields, and two selections that spread the fields over a grid of Galactic longitude (ten bins of 20 degrees), hemisphere and absolute latitude (below 15, 15 to 21 and above 21 degrees; 47 occupied cells), taking either random fields or the richest fields in each cell in proportion to the number of fields in the cell. The densest 184 fields hold 78\% of the planets of all 360, but they lie closest to the plane (mean absolute latitude 14.9 degrees against 18.5 for the whole list, and 41\% of them below 15 degrees against 26\%), where crowding and blending are worst, which the model does not include, and they cover eight of the ten longitude bins. Taking the richest fields in each cell gives 59\%, 16\% more than an average choice, with every longitude bin covered; random fields give the average, 51\%. We propose the spread selection with the richest fields in each cell for phase 1. It samples the whole accessible disk, which is the purpose of the survey, and still gains from the richest field in each region. The field list is in the supplementary files. The model uses one set of occurrence rates for all fields, so it cannot show how the spread improves the measurement of occurrence against Galactic environment.

\begin{longtable}[]{@{}lrrrrr@{}}
\caption{Four selections of 184 of the 360 fields. Share is the fraction of the planets of all 360 fields (model yield for one campaign per field); recovered planets are at a 5\% false-discovery rate. ``Spread'' selections take fields in proportion to the number in each cell of a grid of longitude (ten bins), hemisphere and absolute latitude (47 occupied cells). Random selections are means of 500 draws.} \label{tab:fieldsel} \\
\toprule
\textbf{Selection} & \textbf{Share} & \textbf{Recovered} & \textbf{Longitude bins (of 10)} & \textbf{Cells (of 47)} & \textbf{Mean $|b|$ ($^\circ$)} \\
\midrule
\endhead
Random fields & 51\% & 23,300 & 10.0 & 44 & 18.5 \\
Spread, random in cell & 51\% & 23,100 & 10 & 44 & 18.5 \\
Spread, richest in cell & 59\% & 27,100 & 10 & 44 & 17.2 \\
Densest fields & 78\% & 35,700 & 8 & 30 & 14.9 \\
\bottomrule
\end{longtable}

\textbf{Baseline for the rest of the paper.} Phase 1 is therefore 184 fields chosen to span the disk, with about 27,000 planets recovered at a false-discovery rate of 5\% (23,000 for an average choice), and the full survey is about 46,000. The question posed in Section 2 can be answered as follows: the sample is representative of K and G dwarfs and of periods under about 10\,d; M dwarfs and long periods are thinly sampled whatever the number of fields. These counts come from scaling an injection and recovery test, and the allocation model without recovery is an idealized ceiling, so the recovered counts of Table~\ref{tab:operatingpoints} are the more conservative figures.

\subsection{Photometric Precision Budget} \label{photometric-precision-budget}

The stellar radii in the table below (for example $0.2\,R_\odot$ for M dwarfs) are illustrative round numbers. The yield calculation in Section~\ref{survey-yield-derivation} uses the grid-mean radii of the stellar population, which are larger for M dwarfs ($0.35\,R_\odot$), so transit depths there are smaller than the table suggests.

\textbf{Transit depths by planet/star combination} (depth =
(R\_planet/R\_star)²):

\begin{longtable}[]{@{}lllll@{}}
\toprule
\begin{minipage}[b]{0.17\columnwidth}\raggedright
Planet type\strut
\end{minipage} & \begin{minipage}[b]{0.17\columnwidth}\raggedright
R\_planet (R\_Earth)\strut
\end{minipage} & \begin{minipage}[b]{0.17\columnwidth}\raggedright
M dwarf (R*$\sim$0.2 R\_sun)\strut
\end{minipage} & \begin{minipage}[b]{0.17\columnwidth}\raggedright
K dwarf (R*$\sim$0.7 R\_sun)\strut
\end{minipage} & \begin{minipage}[b]{0.17\columnwidth}\raggedright
G dwarf (R*$\sim$1.0 R\_sun)\strut
\end{minipage}\tabularnewline
\midrule
\endhead
\begin{minipage}[t]{0.17\columnwidth}\raggedright
Earth-size\strut
\end{minipage} & \begin{minipage}[t]{0.17\columnwidth}\raggedright
1.0\strut
\end{minipage} & \begin{minipage}[t]{0.17\columnwidth}\raggedright
$\sim$0.6\%\strut
\end{minipage} & \begin{minipage}[t]{0.17\columnwidth}\raggedright
$\sim$0.05\%\strut
\end{minipage} & \begin{minipage}[t]{0.17\columnwidth}\raggedright
$\sim$0.008\%\strut
\end{minipage}\tabularnewline
\begin{minipage}[t]{0.17\columnwidth}\raggedright
Super-Earth\strut
\end{minipage} & \begin{minipage}[t]{0.17\columnwidth}\raggedright
1.5\strut
\end{minipage} & \begin{minipage}[t]{0.17\columnwidth}\raggedright
$\sim$1.4\%\strut
\end{minipage} & \begin{minipage}[t]{0.17\columnwidth}\raggedright
$\sim$0.1\%\strut
\end{minipage} & \begin{minipage}[t]{0.17\columnwidth}\raggedright
$\sim$0.02\%\strut
\end{minipage}\tabularnewline
\begin{minipage}[t]{0.17\columnwidth}\raggedright
Sub-Neptune\strut
\end{minipage} & \begin{minipage}[t]{0.17\columnwidth}\raggedright
2.5\strut
\end{minipage} & \begin{minipage}[t]{0.17\columnwidth}\raggedright
$\sim$3.9\%\strut
\end{minipage} & \begin{minipage}[t]{0.17\columnwidth}\raggedright
$\sim$0.3\%\strut
\end{minipage} & \begin{minipage}[t]{0.17\columnwidth}\raggedright
$\sim$0.05\%\strut
\end{minipage}\tabularnewline
\begin{minipage}[t]{0.17\columnwidth}\raggedright
Hot Jupiter\strut
\end{minipage} & \begin{minipage}[t]{0.17\columnwidth}\raggedright
11\strut
\end{minipage} & \begin{minipage}[t]{0.17\columnwidth}\raggedright
N/A (rare)\strut
\end{minipage} & \begin{minipage}[t]{0.17\columnwidth}\raggedright
$\sim$6\%\strut
\end{minipage} & \begin{minipage}[t]{0.17\columnwidth}\raggedright
$\sim$1.2\%\strut
\end{minipage}\tabularnewline
\bottomrule
\end{longtable}

Earth-size planets around G dwarfs produce only $\sim$80 ppm
depth --- comparable to what Kepler needed years of continuous
space-based photometry to achieve, and harder still from the ground with scintillation noise added. Earth-size planets around M dwarfs, at
$\sim$0.6\% depth, are comfortably within ground-based
single-visit precision for reasonably bright targets. This
$\sim$75× depth advantage favors M dwarfs at a given photometric precision, but most M dwarfs in the fields are too faint to use it (Section~\ref{survey-yield-derivation}), so the 2,608-planet M-dwarf reference set is small.

\textbf{Rubin's per-exposure photometric precision.} The yield calculation uses the published LSST per-exposure error model \citep{sciencebook2009}, with a 5$\sigma$ single-visit depth of $r=24.42$ for a 30\,s exposure:
\begin{itemize}
\item
  Bright-limited systematics floor: 5\,mmag (about 0.5\%), set by calibration and flat-fielding rather than photon noise.
\item
  The photon-noise-limited regime degrades roughly as a power law with magnitude to the ``knee,'' then steepens toward the 5$\sigma$ depth limit.
\item
  The fractional flux error per exposure is 0.5\% at $r=19$, 0.7\% at $r=20$, 1.1\% at $r=21$, 2.2\% at $r=22$, 5.2\% at $r=23$ and 13\% at $r=24$. Beyond $r\sim$ 23 a single exposure is of little use alone, and the planets at these magnitudes are found only by combining many points in transit.
\end{itemize}
The binned precision over $N$ points improves as $\sim$ $1/\sqrt{N}$ in the photon-noise regime, down to the systematic floor. The detectability gate combines the in-transit points of all the transits in a 30-night campaign: it requires an expected signal-to-noise ratio of at least 7.1 computed from the transit depth, the error per exposure at the host's magnitude and the number of in-transit points, with at least three points in transit.

\textbf{What the gate allows.} Table~\ref{tab:precision-depth} applies this to the planets in the 360 fields, replacing the earlier table of verdicts by planet type. For each host type and planet radius it gives the number of transiting planets, the number that pass the gate (the reference set of Section~\ref{survey-yield-derivation}), and the host magnitude within which 90\% of the planets that pass are found.

\begin{longtable}[]{@{}llrrrrr@{}}
\caption{Transiting planets in the 360 fields that pass the detectability gate, by host type and planet radius. Mean depth is the transit depth averaged over all transiting planets in the row. $r_{90}$ is the host magnitude within which 90\% of the planets passing the gate are found.} \label{tab:precision-depth} \\
\toprule
\textbf{Host} & \textbf{$R_p$ ($R_\oplus$)} & \textbf{Mean depth} & \textbf{Transiting} & \textbf{Pass gate} & \textbf{Share} & \textbf{$r_{90}$} \\
\midrule
\endhead
M & $<1.5$ & 0.08\% & 7,972,000 & 1 & $<0.01$\% & 20.2 \\
M & 1.5--2.5 & 0.29\% & 4,358,000 & 154 & $<0.01$\% & 20.6 \\
M & 2.5--4 & 0.68\% & 1,279,000 & 2,453 & 0.2\% & 21.0 \\
\midrule
K & $<1.5$ & 0.02\% & 3,158,000 & 0 & 0 & --- \\
K & 1.5--2.5 & 0.09\% & 828,000 & 0 & 0 & --- \\
K & 2.5--4 & 0.21\% & 424,000 & 13 & $<0.01$\% & 18.6 \\
K & 4--8 & 0.73\% & 78,700 & 11,781 & 15\% & 21.0 \\
K & $\geq8$ & 3.5\% & 94,800 & 64,338 & 68\% & 22.6 \\
\midrule
G & $<1.5$ & 0.01\% & 1,282,000 & 0 & 0 & --- \\
G & 1.5--2.5 & 0.04\% & 335,000 & 0 & 0 & --- \\
G & 2.5--4 & 0.10\% & 171,000 & 0 & 0 & --- \\
G & 4--8 & 0.36\% & 31,300 & 5,543 & 18\% & 20.2 \\
G & $\geq8$ & 1.7\% & 36,800 & 32,785 & 89\% & 21.3 \\
\bottomrule
\end{longtable}

The table is the quantitative form of the argument in Section~\ref{refined-scientific-framing}. Earth-size and super-Earth planets are lost around all three host types: a transit of 0.01--0.1\% around a K or G dwarf is far below the 0.5\% floor of a single exposure, and around an M dwarf the transits of 0.1--0.3\% are small compared with the error of a typical host, which is faint. Sub-Neptunes pass only around M dwarfs, 0.2\% of them, and only the brightest hosts ($r_{90}=21$, where $r_{90}$ is the host magnitude within which 90\% of the planets passing the gate are found). Neptune- and Saturn-size planets pass in 15--18\% of cases, and Jupiter-size planets in 68--89\%, which is why the sample is dominated by giant planets.

\subsection{Schedule and Review} \label{schedule-extension}

This subsection gives the schedule implied by the staged design, with the same conditions as the rest of this section: Kepler-derived occurrence rates, and recovered counts at a false-discovery rate of 5\% scaled from the injection tests.

\textbf{Time budget.} The model counts telescope time in 40\,s pointings (a 30\,s exposure plus overhead). An observing season is 210 calendar nights, of which 65\% are usable, giving 136.5 usable nights; the mean dark night is 7.9\,h, or 713 pointings. One season at full telescope time is therefore 97,300 pointings. The survey is assumed to receive 90\% of the time, because the right of Chilean astronomers to 10\% of the observing time resumes on June 30, 2036 (Section~\ref{field-selection-and-footprint}); a season is then 87,600 pointings, five seasons are 438,000 (614 nights of full-time use) and ten seasons are 876,000. A 30-night campaign on one field requires 2,377 pointings because nine fields share each 6-minute cycle, so a block of nine fields takes 30 usable nights at full telescope time, and the 360 fields need 855,700 pointings, or 9.8 seasons. If Chile were to release its 10\% in return for taking part in the survey, five seasons would search 205 fields and count about 26,800 planets in the allocation model, 11\% more, and the full survey would take 8.8 seasons; at 80\% of the time five seasons would search 164 fields and count about 21,500. The count scales linearly with the time available.

\textbf{Plan.} Phase 1 is about 20 blocks of nine fields, one after another, over five seasons; phase 2 is about 20 more over 4.8 seasons. Table~\ref{tab:schedule} gives the cumulative progress. A block of nine fields recovers about 1,100 planets (average fields), so the catalogue grows with the survey and the first candidates are available after the first campaign. That lets the pipeline and its vetting be tested on real data before most fields are committed.

\begin{longtable}[]{@{}rrrr@{}}
\caption{Cumulative progress at the end of each season (90\% of the observing time, no targeted follow-up). Recovered planets are at a 5\% false-discovery rate, scaled from the injection tests. ``Average'' takes fields of average yield. ``Spread'' observes the 184 fields of Table~\ref{tab:fieldsel} in phase 1 and the rest in phase 2, in random order within each phase.} \label{tab:schedule} \\
\toprule
\textbf{Season} & \textbf{Fields searched} & \textbf{Recovered, average} & \textbf{Recovered, spread} \\
\midrule
\endhead
1 & 37 & 4,700 & 5,400 \\
2 & 74 & 9,400 & 10,900 \\
3 & 111 & 14,000 & 16,300 \\
4 & 147 & 18,700 & 21,700 \\
5 & 184 & 23,400 & 27,100 \\
6 & 221 & 28,100 & 31,000 \\
7 & 258 & 32,700 & 34,900 \\
8 & 295 & 37,400 & 38,800 \\
9 & 332 & 42,100 & 42,700 \\
10 & 360 & 45,700 & 45,700 \\
\bottomrule
\end{longtable}

The sample is dominated by short periods. In the allocation model 93\% of the planets have periods under 4\,d (about 28\% below 1\,d, 30\% for 1--2\,d, 36\% for 2--4\,d), 5\% have 4--6\,d, and under 2\% are longer than 6\,d. The reason is that three transits fit in a 30-night campaign only for short periods, and that the daily gaps and period aliasing limit the recovery of longer periods (Section~\ref{recovery-reliability}). Planets with periods of tens of days are not a product of this design.

\textbf{Review and decision.} Phase 2 is a decision, not a commitment. We propose a review at the end of Season~3, when 111 fields have been searched and 14,000 to 16,300 planets have been recovered in the model, to compare the real survey with the quantities this section simulates:
\begin{itemize}
    \item the reliability and false-discovery rate of the period search on real data against Table~\ref{tab:reliability} and Table~\ref{tab:operatingpoints};
    \item the number of planets recovered per field against the model's 127 per field of average yield;
    \item the false-positive rate found by vetting the candidates (Section~\ref{filter-strategy}), and the number of hosts bright enough for radial-velocity follow-up.
\end{itemize}
The decision to continue into phase 2 would be taken at the end of phase 1. The outcomes are to continue as planned; to stop after phase 1, with a catalogue of about 23,000 to 27,000 planets in half of the footprint; to move time to a coarser cadence (Table~\ref{tab:cadence-sweep}) or to targeted follow-up (Table~\ref{tab:followup}); or to stop. The criteria and thresholds for each outcome would be set with the Rubin community and are not set here.

\textbf{Limitations.} The calculation pools all telescope time and treats every field as observable on every night of the season. In practice a field is visible for only part of the season, so the order of the blocks must follow the right ascension of the fields, and the choice of phase-1 fields of Section~\ref{staged-design} should be checked against it; visibility may favour a different split between the phases. The model assumes the same completeness in every field, and does not include crowding, weather correlated between nights or the loss of nights to other Rubin programs.

\section{Special Requirements} \label{special-requirements}

\subsection{The Operational Ask} \label{the-operational-ask}

This program requires \textbf{no changes to the Simonyi Survey Telescope, camera, or other hardware}. The specific ask is:

\begin{itemize}
    \item \textbf{Fields.} Phase 1: 184 Galactic-plane fields (roughly 1,800 deg$^2$), chosen from the 360-field candidate list of Section~\ref{field-selection-and-footprint} ($\sim$3,600 deg$^2$) to span the accessible Galactic longitude and latitude and to take the richest fields in each part of it (Section~\ref{staged-design}). Phase 2, decided after phase 1: the remaining 176 fields, completing the 360. (A larger multi-tier version of this ask, scaling toward $\sim$14,400--19,200 deg$^2$, is not proposed; see Section~\ref{relationship-to-the-core-wfd-survey}.)
    \item \textbf{Discovery cadence.} Dedicated cadence flexibility for 30-night campaigns: 30\,s exposures at a 6-minute cadence on each field through the dark night (about 79 visits per field per night), with nine fields interleaved in each cycle. A block of nine fields occupies the telescope for 30 usable nights, about 46 calendar nights; phase 1 needs about 20 such blocks and phase 2 about 20 more.
    \item \textbf{Targeted follow-up.} None in the baseline. A share of the pointings could be reserved for it at a known cost in fields (Table~\ref{tab:followup}).
    \item \textbf{Time.} A 90\% share of Rubin's observing time over five seasons for phase 1, about 438,000 40\,s pointings, or the equivalent of 614 nights of full telescope use, and a further 4.8 seasons (about 418,000 pointings) for phase 2. The 90\% reflects the 10\% of time reserved for Chilean-claimed observations under the underlying Chile/foreign-institution telescope agreements, which resume automatically on June 30, 2036 (see Section~\ref{field-selection-and-footprint}). If Chilean authorities were to release their 10\% for the duration of the survey, phase 1 would search 205 fields and count about 11\% more planets, and the full survey would take 8.8 seasons (Section~\ref{schedule-extension}).
    \item Compatibility with whatever coordinated observing plan is adopted for Rubin's post-LSST operations era; this proposal is intended as an input to the Rubin2036 and Astro2030 processes, not a request to slot into an existing schedule.
\end{itemize}

\subsection{Relationship to the Core WFD Survey} \label{relationship-to-the-core-wfd-survey}

The original LSST survey — including its core cosmological Wide-Fast-Deep (WFD) program and associated Deep Drilling Fields (DDFs) — concludes on June 30, 2036, after its 10-year run. There will be no active WFD or DDF program for this proposal to dilute; the relevant question instead is how this program is positioned against the other post-LSST science cases now being developed through the Rubin2036 process and the committees that will consolidate them ahead of the Astro2030 Decadal Survey. DOE and NSF, Rubin's primary funders, have historically prioritized the cosmology, dark energy, and dark matter science that drove the original WFD design, and continuation proposals for that science are likely to be among this program's strongest competitors for post-2036 time.

This white paper presents a \textbf{staged core survey}: a candidate footprint of $\sim$360 Galactic-plane fields (Section 3.4), of which phase 1 searches 184 and phase 2 the rest, rather than a larger multi-tier design. That larger design (extending to $\sim$14,400--19,200 deg$^2$ and 1,500--2,000 fields) is not proposed here; it remains a candidate for a possible later white paper, which will only be pursued if justified by the results of this core survey. The staging makes the first ask modest and the full ask visible: phase 1 on its own is a self-contained census of half of the footprint, and the decision to continue can be taken on its results. Anchoring this proposal to a core whose yield has been simulated and tested, rather than to an untested extrapolation, is intended to make it a stronger, more defensible first ask relative to the other post-LSST science cases described above.

\subsection{Chilean Engagement and Co-Leadership} \label{chilean-engagement-and-co-leadership}

Proposed co-lead: \textbf{Claudio Cáceres (Universidad Andrés Bello, Santiago, Chile)}. The survey needs Chile's 10\% share of the observing time to resume or to be released, so how Chilean institutions take part matters to its design (Section~\ref{schedule-extension}). Several arrangements are possible and none is agreed: early access to the survey data for the Chilean community, as under the present Rubin--Chile arrangements; a call for proposals to the Chilean community for survey-like projects that use the 10\%, as for 4MOST; or an arrangement like that of SDSS-V, with early data access and participation in papers. Exchange and training, such as student visits, a summer school and a data workshop hosted in Chile, could follow the support that Rubin now gives to Chilean astronomy. Any call would pass through a time allocation committee; the current agreement is held by Universidad de Chile, which would be the natural place to restart the coordination, and the national science authorities would also need to agree. The outcome depends on how Rubin is operated after 2036 and on the negotiation that succeeds the current agreement.

\subsection{Immediate Next Steps} \label{immediate-next-steps}

This science case originated at the KIPAC workshop (Kavli Institute at Stanford / SLAC / NOIRLab, August 3--5, 2026), where it was developed within the observational-cadence working group as a candidate use of Rubin for the post-LSST era. The immediate next steps are to complete this white paper and post it to arXiv, to write a two-page Research Note of the American Astronomical Society that summarises it, and to present it at the Rubin2036 II workshop (NOIRLab, Tucson, 9--11 March 2027), whose contributions will feed a Science Book due at the end of 2028. Continued engagement with the broader exoplanet community, including at the Bridging Horizons meeting in Santiago (November 2026), which members of the team attended, remains valuable for coordinating methodology and building collaborations.

Table~\ref{tab:roadmap} lists the milestones that are fixed by external schedules and those that are still to be set. Release dates for Gaia and for Rubin data products are as published by ESA and by Rubin Observatory and may change; the dates of the ELT and of ANDES are the expected ones.

{\small\setlength{\tabcolsep}{4pt}
\begin{longtable}[]{@{}p{0.52\textwidth}p{0.44\textwidth}@{}}
\caption{Road map. Dates are set by other projects unless they are marked as proposed or planned.} \label{tab:roadmap} \\
\toprule
\textbf{Milestone} & \textbf{Target date} \\
\midrule
\endhead
Bridging Horizons meeting, Santiago (community contacts) & November 2026 (held) \\
Gaia DR4 release & 2 December 2026 (released) \\
Complete Rubin Data Preview 2 & Targeted for 15 December 2026 (early release 27 July 2026) \\
White paper, first release, posted to arXiv & December 2026 (submitted) \\
White paper, second release (adds the Gaia complementarity text) & January 2027 (planned) \\
Research Note to the AAS & Proposed for early 2027 \\
Rubin2036 II workshop, NOIRLab, Tucson & 9--11 March 2027 \\
Formal cadence proposal to Rubin survey planning & To be set \\
Rubin2036 Science Book & By the end of 2028 \\
Testing against early LSST data & After LSST Data Release 1, expected between July and November 2028 \\
ELT operations; ANDES installed on the ELT & 2030; mid-2030s \\
Gaia DR5 release & Not before the end of 2030 \\
Survey start (phase 1) & After LSST ends on 30 June 2036 \\
Phase-1 candidate catalogue (184 fields) & After Season 5, about 2041 \\
Full catalogue (360 fields), if phase 2 proceeds & After Season 10, about 2046 \\
\bottomrule
\end{longtable}}

\section{Acknowledgements} \label{acknowledgements}

\begin{itemize}

\item
  The authors thank Joshua Pepper for advice and consultation during the development of this work.

\item
  The authors acknowledge the support of the National AI Platform of the Office for Information Technologies and eGovernment of the Republic of Serbia.

\item
  The authors acknowledge Research Computing at Arizona State University for providing computing resources that have contributed to the research results reported within this paper \citep{jennewein2023}.

\item
  C.C. acknowledges support by ANID BASAL project FB210003.

\end{itemize}

\appendix

\section{Input parameters of the simulated planets}

\begin{figure*}[ht]
\centering
\includegraphics[width=\textwidth]{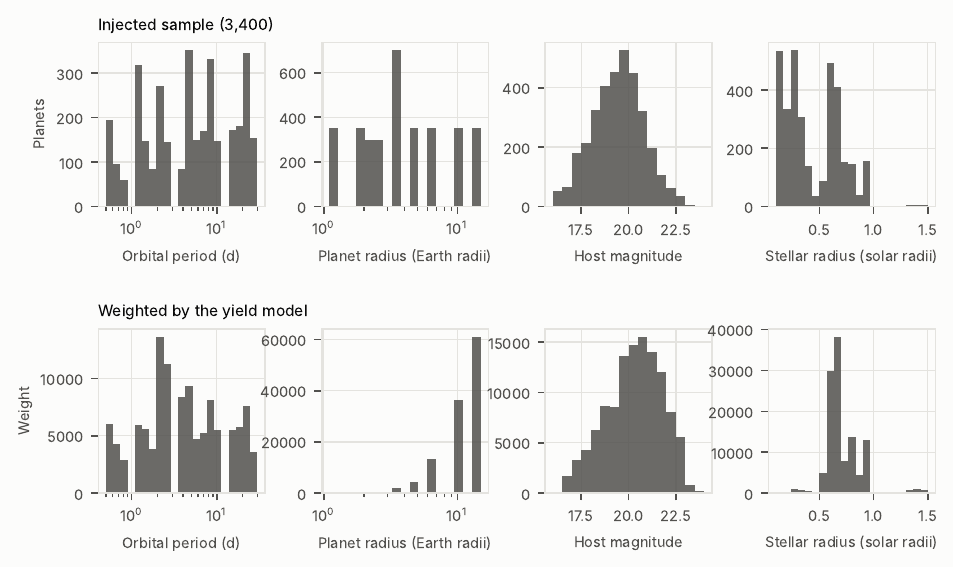}
\caption{Input parameters of the injected planets in the primary set: orbital period, planet radius, host magnitude and stellar radius. Top: the 3,400 injected planets (50 in each of 68 cells of host class, period bin and radius). Bottom: the same planets weighted by the yield model, as in the percentages of Table~\ref{tab:searchcomparison}. The planet radii are discrete classes.}
\label{fig:inputs}
\end{figure*}

Figure~\ref{fig:inputs} shows the input parameters of the 3,400 planets injected in the primary set of Section~\ref{search-comparison}.

\section{Examples of detrending and of periodograms}\label{app:examples}

The figures of this appendix are illustrations of single simulated cases, each drawn from the primary set of Section~\ref{search-comparison} and regenerated with a new noise realisation; they are not the stored cases of the test, and the outcome of each is that of the search on the realisation shown. The detrending is the subtraction of each night's median flux, applied to light curves with 0.1\% per-night red noise (Section~\ref{search-comparison}, Limitations); it is an illustration, and the counts of this paper do not use it.

\begin{figure*}[ht]
\centering
\includegraphics[width=0.95\textwidth]{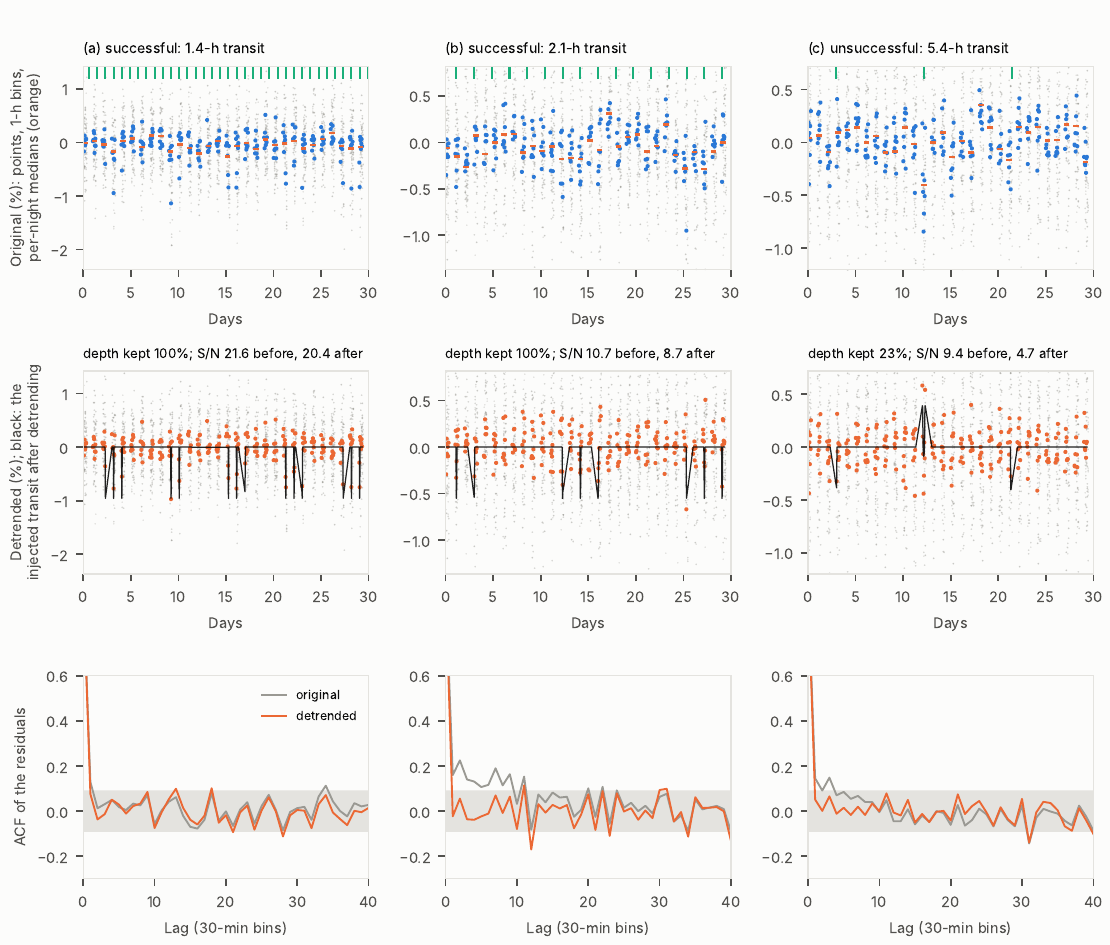}
\caption{Examples of successful and unsuccessful detrending. (a) A planet of period 0.862 d and transit duration 82 min (depth 0.79\%); (b) $P=1.862$ d, 127 min (0.46\%); (c) $P=9.243$ d, 326 min (0.39\%), hosts of $r=17.1$, 16.9 and 18.2. Top: original light curve with 0.1\% per-night red noise (grey points, 6-minute exposures; blue, 1-hour bins; orange bars, nightly median; green ticks, predicted transits). Middle: the light curve after subtracting the nightly median (orange, 1-hour bins), with the injected transit as it appears after the same subtraction in black; the title gives the fraction of the transit depth that remains and the signal-to-noise ratio of the search before and after detrending. Bottom: autocorrelation function of the residuals about the true transit, in 30-minute bins, before (grey) and after (orange) detrending; the shaded band is the 95\% range for white noise.}
\label{fig:detrendex}
\end{figure*}

Figure~\ref{fig:detrendex} shows three cases. A planet whose transit lasts 1.4 hours (a) and one whose transit lasts 2.1 hours (b) keep all of their depth after the detrending, and the period is recovered before and after it, with a lower signal-to-noise ratio afterwards (21.6 to 20.4, and 10.7 to 8.7). A transit of 5.4 hours (c) fills most of a night, so the median of that night follows the transit and 77\% of its depth is subtracted; the signal-to-noise ratio of the search falls from 9.4 to 4.7, below the threshold, and the planet is lost. The autocorrelation of the residuals about the true transit, in 30-minute bins, shows the nightly offsets as a positive autocorrelation up to lags of about 5 hours in (b) and (c); it is removed by the detrending. Long transits, of about 5 hours or more, are therefore the ones at risk from a per-night detrending; for them a fit of the transit together with the trend would be needed.

\begin{figure*}[ht]
\centering
\includegraphics[width=\textwidth]{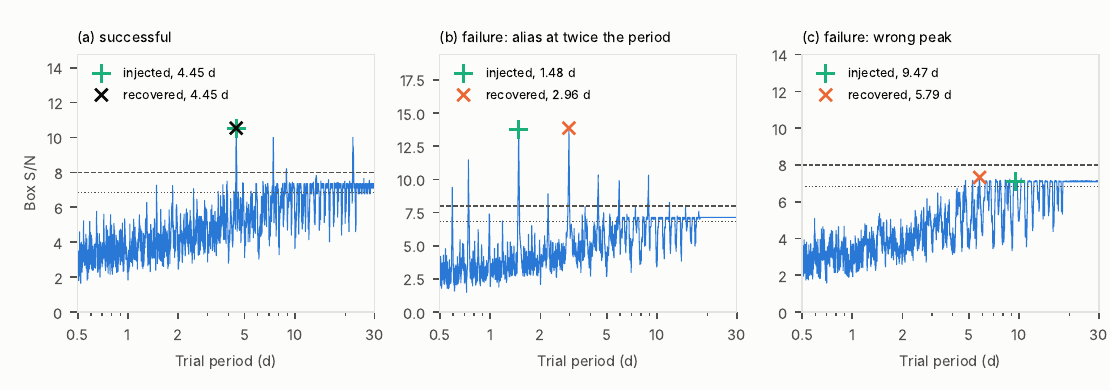}
\caption{Examples of successful and unsuccessful periodograms in the white-noise model: signal-to-noise ratio of the best box against trial period. (a) Successful: planet of 9.8\,$R_\oplus$ at $P=4.45$ d, three events, recovered at 4.45 d with a signal-to-noise ratio of 10.5. (b) Failure by an alias: 6.9\,$R_\oplus$ at $P=1.48$ d, recovered at twice the period (2.96 d) at 13.9, against 13.8 at the true period. (c) Failure at a wrong peak: 6.9\,$R_\oplus$ at $P=9.47$ d, two events, recovered at 5.79 d at 7.3, against 7.1 at the true period. Green plus: injected period; cross: recovered period. Dashed and dotted lines: signal-to-noise cuts of 8.0 and 6.84. The flat level at long periods comes from single events, which do not meet the two-event requirement.}
\label{fig:pgex}
\end{figure*}

Figure~\ref{fig:pgex} shows periodograms of three planets in the white-noise model. In (a) the true period gives the highest peak. In (b) the peak at twice the true period (2.96 d) has the same signal-to-noise ratio as the peak at the true period (13.9 and 13.8), and the search takes it; aliases of this kind are the orange points of Figure~\ref{fig:periodio}. In (c) a planet of 9.5 days has only two transits in the nights observed, and the highest peak (7.3, at 5.8 d) is a chance combination of noise points; the peak at the true period reaches 7.1. This planet is detected by the 6.84 cut used in the search comparison but would not pass the cut of 8.0 used for the counts.

\clearpage
\bibliographystyle{aasjournalv7}
\bibliography{references.bib}

\begin{thebibliography}{}
\expandafter\ifx\csname natexlab\endcsname\relax\def\natexlab#1{#1}\fi
\providecommand{\url}[1]{\href{#1}{#1}}
\providecommand{\dodoi}[1]{doi:~\href{http://doi.org/#1}{\nolinkurl{#1}}}
\providecommand{\doeprint}[1]{\href{http://ascl.net/#1}{\nolinkurl{http://ascl.net/#1}}}
\providecommand{\doarXiv}[1]{\href{https://arxiv.org/abs/#1}{\nolinkurl{https://arxiv.org/abs/#1}}}

\bibitem[{T.~A. {Berger} {et~al.}(2020){Berger}, {Huber}, {Gaidos}, {van
  Saders}, \& {Weiss}}]{berger2020}
{Berger}, T.~A., {Huber}, D., {Gaidos}, E., {van Saders}, J.~L., \& {Weiss},
  L.~M. 2020, \bibinfo{title}{{The Gaia-Kepler Stellar Properties Catalog. II.
  Planet Radius Demographics as a Function of Stellar Mass and Age},} arXiv
  e-prints, arXiv:2005.14671, \dodoi{10.48550/arXiv.2005.14671}

\bibitem[{F.~B. {Bianco} {et~al.}(2022){Bianco}, {Jones}, {Ivezi{\'c}}, {Ritz},
  \& {Rubin Observatory Project Science Team}}]{bianco2022}
{Bianco}, F.~B., {Jones}, R.~L., {Ivezi{\'c}}, {\v{Z}}., {Ritz}, S.~M., \&
  {Rubin Observatory Project Science Team}. 2022, {PSTN-054: Updated estimates
  of the Rubin system throughput and expected LSST image depth}, Tech. rep.,
  NSF-DOE Vera C. Rubin Observatory, \dodoi{10.71929/RUBIN/2584366}

\bibitem[{C. {Boettner} {et~al.}(2024){Boettner}, {Viswanathan}, \&
  {Dayal}}]{boettner2024}
{Boettner}, C., {Viswanathan}, A., \& {Dayal}, P. 2024,
  \bibinfo{title}{{Exoplanets across Galactic stellar populations with PLATO:
  Estimating exoplanet yields around FGK stars for the thin disk, thick disk,
  and stellar halo},} Astronomy \& Astrophysics, 692, A150,
  \dodoi{10.1051/0004-6361/202451537}

\bibitem[{D.-C. {Chen} {et~al.}(2026){Chen}, {Xie}, {Zhou},
  {et~al.}}]{chen2026}
{Chen}, D.-C., {Xie}, J.-W., {Zhou}, J.-L., {et~al.} 2026, \bibinfo{title}{{The
  origin and tidal evolution of hot Jupiters constrained by a broken
  age--frequency relation},} Nature Astronomy, 10, 92,
  \dodoi{10.1038/s41550-025-02693-6}

\bibitem[{S. {Corley} {et~al.}(2026){Corley}, {Feigelson}, {C{\'a}ceres},
  {Cuevas-Otahola}, \& {Kova{\v c}evi{\'c}}}]{corley2026}
{Corley}, S., {Feigelson}, E.~D., {C{\'a}ceres}, C., {Cuevas-Otahola}, B., \&
  {Kova{\v c}evi{\'c}}, A.~B. 2026, \bibinfo{title}{{Predictions of Transiting
  Exoplanet Confirmations from Rubin LSST Surveys},} \apjs, 285, 60,
  \dodoi{10.3847/1538-4365/ae8260}

\bibitem[{R.~I. {Dawson} \& J.~A. {Johnson}(2018){Dawson} \&
  {Johnson}}]{dawson2018}
{Dawson}, R.~I., \& {Johnson}, J.~A. 2018, \bibinfo{title}{{Origins of Hot
  Jupiters},} Annual Review of Astronomy and Astrophysics, 56, 175,
  \dodoi{10.1146/annurev-astro-081817-051853}

\bibitem[{C.~D. {Dressing} \& D. {Charbonneau}(2015){Dressing} \&
  {Charbonneau}}]{dressing2015}
{Dressing}, C.~D., \& {Charbonneau}, D. 2015, \bibinfo{title}{{The Occurrence
  of Potentially Habitable Planets Orbiting M Dwarfs Estimated from the Full
  Kepler Dataset and an Empirical Measurement of the Detection Sensitivity},}
  \apj, 807, 45, \dodoi{10.1088/0004-637X/807/1/45}

\bibitem[{T. {Fawcett}(2006){Fawcett}}]{fawcett2006}
{Fawcett}, T. 2006, \bibinfo{title}{{An introduction to ROC analysis},} Pattern
  Recognition Letters, 27, 861, \dodoi{10.1016/j.patrec.2005.10.010}

\bibitem[{J.~J. {Fortney} {et~al.}(2021){Fortney}, {Dawson}, \&
  {Komacek}}]{fortney2021}
{Fortney}, J.~J., {Dawson}, R.~I., \& {Komacek}, T.~D. 2021,
  \bibinfo{title}{{Hot Jupiters: Origins, Structure, Atmospheres},} Journal of
  Geophysical Research (Planets), 126, e2020JE006629,
  \dodoi{10.48550/arXiv.2102.05064}

\bibitem[{ {Gaia Collaboration} {et~al.}(2023{\natexlab{a}}){Gaia
  Collaboration}, {Recio-Blanco}, {Kordopatis}, {de Laverny}, {Palicio},
  {Spagna}, {Spina}, {et~al.}}]{gaiarecio2023}
{Gaia Collaboration}, {Recio-Blanco}, A., {Kordopatis}, G., {et~al.}
  2023{\natexlab{a}}, \bibinfo{title}{{Gaia Data Release 3: Chemical
  cartography of the Milky Way},} Astronomy \& Astrophysics,
  \dodoi{10.1051/0004-6361/202243511}

\bibitem[{ {Gaia Collaboration} {et~al.}(2023{\natexlab{b}}){Gaia
  Collaboration}, {Vallenari}, {Brown}, {Prusti}, {de Bruijne}, {Arenou},
  {Babusiaux}, {Biermann}, {Creevey}, {Ducourant}, {Evans}, {Eyer}, {Guerra},
  {Hutton}, {Jordi}, {Klioner}, {Lammers}, {Lindegren}, {Luri}, {Mignard},
  {Panem}, {Pourbaix}, {Randich}, {Sartoretti}, {Soubiran}, {Tanga}, {Walton},
  {Bailer-Jones}, {Bastian}, {Drimmel}, {Jansen}, {Katz}, {Lattanzi}, {van
  Leeuwen}, {Bakker}, {Cacciari}, {Casta{\~n}eda}, {De Angeli}, {Fabricius},
  {Fouesneau}, {Fr{\'e}mat}, {Galluccio}, {Guerrier}, {Heiter}, {Masana},
  {Messineo}, {Mowlavi}, {Nicolas}, {Nienartowicz}, {Pailler}, {Panuzzo},
  {Riclet}, {Roux}, {Seabroke}, {Sordo}, {Th{\'e}venin}, {Gracia-Abril},
  {Portell}, {Teyssier}, {Altmann}, {Andrae}, {Audard}, {Bellas-Velidis},
  {Benson}, {Berthier}, {Blomme}, {Burgess}, {Busonero}, {Busso},
  {C{\'a}novas}, {Carry}, {Cellino}, {Cheek}, {Clementini}, {Damerdji},
  {Davidson}, {de Teodoro}, {Nu{\~n}ez Campos}, {Delchambre}, {Dell'Oro},
  {Esquej}, {Fern{\'a}ndez-Hern{\'a}ndez}, {Fraile}, {Garabato},
  {Garc{\'\i}a-Lario}, {Gosset}, {Haigron}, {Halbwachs}, {Hambly}, {Harrison},
  {Hern{\'a}ndez}, {Hestroffer}, {Hodgkin}, {Holl}, {Jan{\ss}en}, {Jevardat de
  Fombelle}, {Jordan}, {Krone-Martins}, {Lanzafame}, {L{\"o}ffler}, {Marchal},
  {Marrese}, {Moitinho}, {Muinonen}, {Osborne}, {Pancino}, {Pauwels},
  {Recio-Blanco}, {Reyl{\'e}}, {Riello}, {Rimoldini}, {Roegiers}, {Rybizki},
  {Sarro}, {Siopis}, {Smith}, {Sozzetti}, {Utrilla}, {van Leeuwen}, {Abbas},
  {{\'A}brah{\'a}m}, {Abreu Aramburu}, {Aerts}, {Aguado}, {Ajaj},
  {Aldea-Montero}, {Altavilla}, {{\'A}lvarez}, {Alves}, {Anders}, {Anderson},
  {Anglada Varela}, {Antoja}, {Baines}, {Baker}, {Balaguer-N{\'u}{\~n}ez},
  {Balbinot}, {Balog}, {Barache}, {Barbato}, {Barros}, {Barstow},
  {Bartolom{\'e}}, {Bassilana}, {Bauchet}, {Becciani}, {Bellazzini},
  {Berihuete}, {Bernet}, {Bertone}, {Bianchi}, {Binnenfeld}, {Blanco-Cuaresma},
  {Blazere}, {Boch}, {Bombrun}, {Bossini}, {Bouquillon}, {Bragaglia},
  {Bramante}, {Breedt}, {Bressan}, {Brouillet}, {Brugaletta}, {Bucciarelli},
  {Burlacu}, {Butkevich}, {Buzzi}, {Caffau}, {Cancelliere}, {Cantat-Gaudin},
  {Carballo}, {Carlucci}, {Carnerero}, {Carrasco}, {Casamiquela}, {Castellani},
  {Castro-Ginard}, {Chaoul}, {Charlot}, {Chemin}, {Chiaramida}, {Chiavassa},
  {Chornay}, {Comoretto}, {Contursi}, {Cooper}, {Cornez}, {Cowell}, {Crifo},
  {Cropper}, {Crosta}, {Crowley}, {Dafonte}, {Dapergolas}, {David}, {David},
  {de Laverny}, {De Luise}, \& {De March}}]{gaia2023}
{Gaia Collaboration}, {Vallenari}, A., {Brown}, A.~G.~A., {et~al.}
  2023{\natexlab{b}}, \bibinfo{title}{{Gaia Data Release 3. Summary of the
  content and survey properties},} \aap, 674, A1,
  \dodoi{10.1051/0004-6361/202243940}

\bibitem[{E. {Grishin} {et~al.}(2026){Grishin}, {Winter}, \&
  {Alvarado-Montes}}]{grishin2026}
{Grishin}, E., {Winter}, J., \& {Alvarado-Montes}, J.~A. 2026,
  \bibinfo{title}{{Substantial hot Jupiter formation through galactic
  perturbations of old wide binary stars},} Nature Astronomy,
  \dodoi{10.1038/s41550-026-03012-3}

\bibitem[{M. {Hippke} \& R. {Heller}(2019){Hippke} \& {Heller}}]{hippke2019}
{Hippke}, M., \& {Heller}, R. 2019, \bibinfo{title}{{Optimized transit
  detection algorithm to search for periodic transits of small planets},} \aap,
  623, A39, \dodoi{10.1051/0004-6361/201834672}

\bibitem[{D.~C. {Hsu} {et~al.}(2019){Hsu}, {Ford}, {Ragozzine}, \&
  {Ashby}}]{hsu2019}
{Hsu}, D.~C., {Ford}, E.~B., {Ragozzine}, D., \& {Ashby}, K. 2019,
  \bibinfo{title}{{Occurrence Rates of Planets Orbiting FGK Stars: Combining
  Kepler DR25, Gaia DR2, and Bayesian Inference},} \aj, 158, 109,
  \dodoi{10.3847/1538-3881/ab31ab}

\bibitem[{D.~M. {Jennewein} {et~al.}(2023){Jennewein} {et~al.}}]{jennewein2023}
{Jennewein}, D.~M., {et~al.} 2023, \bibinfo{title}{{The Sol Supercomputer at
  Arizona State University},} in Practice and Experience in Advanced Research
  Computing (PEARC '23) (Association for Computing Machinery), 296--301,
  \dodoi{10.1145/3569951.3597573}

\bibitem[{G. {Kov{\'a}cs} {et~al.}(2002){Kov{\'a}cs}, {Zucker}, \&
  {Mazeh}}]{kovacs2002}
{Kov{\'a}cs}, G., {Zucker}, S., \& {Mazeh}, T. 2002, \bibinfo{title}{{A
  box-fitting algorithm in the search for periodic transits},} \aap, 391, 369,
  \dodoi{10.1051/0004-6361:20020802}

\bibitem[{ {LSST Science Collaboration} {et~al.}(2009){LSST Science
  Collaboration}, {Abell}, {Allison}, {Anderson}, {Andrew}, {Angel}, {Armus},
  {Arnett}, {Asztalos}, {Axelrod}, {Bailey}, {Ballantyne}, {Bankert},
  {Barkhouse}, {Barr}, {Barrientos}, {Barth}, {Bartlett}, {Becker}, {Becla},
  {Beers}, {Bernstein}, {Biswas}, {Blanton}, {Bloom}, {Bochanski}, {Boeshaar},
  {Borne}, {Bradac}, {Brandt}, {Bridge}, {Brown}, {Brunner}, {Bullock},
  {Burgasser}, {Burge}, {Burke}, {Cargile}, {Chandrasekharan}, {Chartas},
  {Chesley}, {Chu}, {Cinabro}, {Claire}, {Claver}, {Clowe}, {Connolly}, {Cook},
  {Cooke}, {Cooray}, {Covey}, {Culliton}, {de Jong}, {de Vries}, {Debattista},
  {Delgado}, {Dell'Antonio}, {Dhital}, {Di Stefano}, {Dickinson}, {Dilday},
  {Djorgovski}, {Dobler}, {Donalek}, {Dubois-Felsmann}, {Durech},
  {Eliasdottir}, {Eracleous}, {Eyer}, {Falco}, {Fan}, {Fassnacht}, {Ferguson},
  {Fernandez}, {Fields}, {Finkbeiner}, {Figueroa}, {Fox}, {Francke}, {Frank},
  {Frieman}, {Fromenteau}, {Furqan}, {Galaz}, {Gal-Yam}, {Garnavich},
  {Gawiser}, {Geary}, {Gee}, {Gibson}, {Gilmore}, {Grace}, {Green}, {Gressler},
  {Grillmair}, {Habib}, {Haggerty}, {Hamuy}, {Harris}, {Hawley}, {Heavens},
  {Hebb}, {Henry}, {Hileman}, {Hilton}, {Hoadley}, {Holberg}, {Holman},
  {Howell}, {Infante}, {Ivezic}, {Jacoby}, {Jain}, {R}, {Jedicke}, {Jee},
  {Garrett Jernigan}, {Jha}, {Johnston}, {Jones}, {Juric}, {Kaasalainen},
  {Styliani}, {Kafka}, {Kahn}, {Kaib}, {Kalirai}, {Kantor}, {Kasliwal},
  {Keeton}, {Kessler}, {Knezevic}, {Kowalski}, {Krabbendam}, {Krughoff},
  {Kulkarni}, {Kuhlman}, {Lacy}, {Lepine}, {Liang}, {Lien}, {Lira}, {Long},
  {Lorenz}, {Lotz}, {Lupton}, {Lutz}, {Macri}, {Mahabal}, {Mandelbaum},
  {Marshall}, {May}, {McGehee}, {Meadows}, {Meert}, {Milani}, {Miller},
  {Miller}, {Mills}, {Minniti}, {Monet}, {Mukadam}, {Nakar}, {Neill}, {Newman},
  {Nikolaev}, {Nordby}, {O'Connor}, {Oguri}, {Oliver}, {Olivier}, {Olsen},
  {Olsen}, {Olszewski}, {Oluseyi}, {Padilla}, {Parker}, {Pepper}, {Peterson},
  {Petry}, {Pinto}, {Pizagno}, {Popescu}, {Prsa}, {Radcka}, {Raddick},
  {Rasmussen}, {Rau}, {Rho}, {Rhoads}, {Richards}, {Ridgway}, {Robertson},
  {Roskar}, {Saha}, {Sarajedini}, {Scannapieco}, {Schalk}, {Schindler}, \&
  {Schmidt}}]{sciencebook2009}
{LSST Science Collaboration}, {Abell}, P.~A., {Allison}, J., {et~al.} 2009,
  \bibinfo{title}{{LSST Science Book, Version 2.0},} arXiv e-prints,
  arXiv:0912.0201, \dodoi{10.48550/arXiv.0912.0201}

\bibitem[{ {NASA Exoplanet Archive}(2026){NASA Exoplanet Archive}}]{nexsci2026}
{NASA Exoplanet Archive}. 2026, {Exoplanet and Candidate Statistics},,
  \url{https://exoplanetarchive.ipac.caltech.edu/docs/counts_detail.html},
  accessed 2026 December 8

\bibitem[{C. {Padois} {et~al.}(2025){Padois}, {del Ser}, {Anders}, {Amarante},
  {Perottoni}, {Hajnik}, {Souto}, {Feliciano-Souza}, {Kawata}, \&
  {Martioli}}]{padois2025}
{Padois}, C., {del Ser}, D., {Anders}, F., {et~al.} 2025,
  \bibinfo{title}{{Modelling the Milky Way's exoplanet population based on
  cosmological galaxy simulations},} Astronomy \& Astrophysics, 704, A275,
  \dodoi{10.1051/0004-6361/202557051}

\bibitem[{B.~P. {Powell} {et~al.}(2022){Powell}, {Kruse}, {Montet},
  {Feinstein}, {Lewis}, {Foreman-Mackey}, {Barclay}, {Quintana}, {Col{\'o}n},
  {Kostov}, {Boyd}, {Smale}, {Mullally}, {Schlieder}, {Schnittman}, {Carroll},
  {Carriere}, {Salmon}, {Strong}, {Acks}, {Pfaff}, {Gerner}, \&
  {Burch}}]{powell2022}
{Powell}, B.~P., {Kruse}, E., {Montet}, B.~T., {et~al.} 2022,
  \bibinfo{title}{{The NASA GSFC TESS Full Frame Image Light Curve Data Set},}
  Research Notes of the American Astronomical Society, 6, 111,
  \dodoi{10.3847/2515-5172/ac74c4}

\bibitem[{H. {Rauer} {et~al.}(2025){Rauer} {et~al.}}]{rauer2025}
{Rauer}, H., {et~al.} 2025, \bibinfo{title}{{The PLATO mission},} Experimental
  Astronomy, 59

\bibitem[{P. {S{\'a}nchez-S{\'a}ez} {et~al.}(2021){S{\'a}nchez-S{\'a}ez},
  {Reyes}, {Valenzuela}, {F{\"o}rster}, {Eyheramendy}, {Elorrieta}, {Bauer},
  {Cabrera-Vives}, {Est{\'e}vez}, {Catelan}, {Pignata}, {Huijse}, {De Cicco},
  {Ar{\'e}valo}, {Carrasco-Davis}, {Abril}, {Kurtev}, {Borissova}, {Arredondo},
  {Castillo-Navarrete}, {Rodriguez}, {Ruz-Mieres}, {Moya},
  {Sabatini-Gacit{\'u}a}, {Sep{\'u}lveda-Cobo}, \&
  {Camacho-I{\~n}iguez}}]{sanches-saez2021}
{S{\'a}nchez-S{\'a}ez}, P., {Reyes}, I., {Valenzuela}, C., {et~al.} 2021,
  \bibinfo{title}{{Alert Classification for the ALeRCE Broker System: The Light
  Curve Classifier},} \aj, 161, 141, \dodoi{10.3847/1538-3881/abd5c1}

\bibitem[{L.~C. {Smith} {et~al.}(2025){Smith}, {Ahmed}, {De Angeli}, {Burgess},
  {Busso}, {Ford}, {Harrison}, {Hodgkin}, {Irwin}, {Rixon}, \&
  {Walton}}]{smith2025}
{Smith}, L.~C., {Ahmed}, S., {De Angeli}, F., {et~al.} 2025,
  \bibinfo{title}{{CETRA: A fast, sensitive exoplanet transit detection
  algorithm implemented for GPUs},} \mnras, 539, 297.
\newblock \doarXiv{2503.20875}

\bibitem[{G.~J. {Talens} {et~al.}(2026){Talens}, {Smith}, {Malavolta},
  {Garcia}, {Hodgkin}, \& {Aigrain}}]{talens2026}
{Talens}, G.~J., {Smith}, L.~C., {Malavolta}, L., {et~al.} 2026,
  \bibinfo{title}{{Detecting Transiting Exoplanets in Simulated PLATO Data: A
  Comparison of Light Curve Filter and Transit Search Algorithms},} arXiv
  e-prints.
\newblock \doarXiv{2609.15493}

\bibitem[{S.~K. {Terry} {et~al.}(2026){Terry}, {Bachelet}, {Zohrabi}, {Verma},
  {Crisp}, {Huston}, {McGee}, {Penny}, {Abrams}, {Albrow}, {Anderson},
  {Bagheri}, {Beaulieu}, {Bellini}, {Bennett}, {Bergsten}, {Bhadra},
  {Bhattacharya}, {Bond}, {Bozza}, {Brandon}, {Calchi Novati}, {Carey},
  {Christiansen}, {DeRocco}, {Gaudi}, {Hulberg}, {Ishitani Silva}, {Jones},
  {Kerins}, {Khakpash}, {Kruszy{\'n}ska}, {Lam}, {Lu}, {Malpas}, {Miyazaki},
  {Mr{\'o}z}, {Murlidhar}, {Nataf}, {Newman}, {Olmschenk}, {Poleski}, {Ranc},
  {Rattenbury}, {Rybicki}, {Saggese}, {Sobeck}, {Stassun}, {Stephan}, {Street},
  {Sumi}, {Suzuki}, {Vandorou}, {Vyas}, {Yee}, {Zang}, {Zhang}, \& {Roman
  Galactic Exoplanet Survey Project Infrastructure Team}}]{terry2026}
{Terry}, S.~K., {Bachelet}, E., {Zohrabi}, F., {et~al.} 2026,
  \bibinfo{title}{{Predictions of the Nancy Grace Roman Space Telescope
  Galactic Exoplanet Survey. IV. Lens Mass and Distance Measurements},} \aj,
  171, 212, \dodoi{10.3847/1538-3881/ae43e6}

\bibitem[{Z.-L. {Tu} {et~al.}(2022){Tu}, {Wu}, {Wang}, {Zhang}, {Liu}, \&
  {Wang}}]{tu2022}
{Tu}, Z.-L., {Wu}, Q., {Wang}, W., {et~al.} 2022,
  \bibinfo{title}{{Convolutional Neural Networks for Searching Superflares from
  Pixel-level Data of the Transiting Exoplanet Survey Satellite},} \apj, 935,
  90, \dodoi{10.3847/1538-4357/ac7f2c}

\bibitem[{R.~F. {Wilson} {et~al.}(2023){Wilson}, {Barclay}, {Powell},
  {Schlieder}, {Hedges}, {Montet}, {Quintana}, {McDonald}, {Penny}, {Espinoza},
  \& {Kerins}}]{wilson2023}
{Wilson}, R.~F., {Barclay}, T., {Powell}, B.~P., {et~al.} 2023,
  \bibinfo{title}{{Transiting Exoplanet Yields for the Roman Galactic Bulge
  Time Domain Survey Predicted from Pixel-level Simulations},} \apjs, 269,
  \dodoi{10.3847/1538-4365/acf3df}

\end{thebibliography}
\end{document}